\documentclass{aa} 
\usepackage{comment}
\usepackage[switch]{lineno}
\usepackage{graphicx}
\usepackage{textcomp}
\usepackage{txfonts}
\usepackage{natbib}
\usepackage{color}
\usepackage{lipsum}
\usepackage{hyperref}
\hypersetup{colorlinks=True,citecolor=blue,allcolors=blue}
\usepackage{tabularx}
\usepackage{tabu}
\usepackage{float}
\usepackage{academicons}
\usepackage{xcolor}
\usepackage{orcidlink}
\usepackage{longtable}
\usepackage{supertabular}
\usepackage{multirow}
\usepackage{ltablex} 
\usepackage{booktabs}
\usepackage[utf8]{inputenc}
\usepackage[table]{xcolor} 
\usepackage{stfloats}

\begin{document}

\authorrunning{Castignani, Calvi \& Toni}

\titlerunning{The  Protocluster Environments of Little Red Dots}

\title{The Protocluster Environments of Little Red Dots}

\author{Gianluca Castignani \inst{1}\thanks{All authors contributed equally to this work.}\orcidlink{0009-0005-3133-1157}
          \and
          Rosa Calvi \inst{2}\orcidlink{0000-0002-1462-9462} 
          \and
          Greta Toni \inst{1,3,4}\orcidlink{0009-0005-3133-1157}
}

\institute{
     INAF - Osservatorio  di  Astrofisica  e  Scienza  dello  Spazio di  Bologna,  via  Gobetti  93/3, 40129  Bologna,  Italy 
\and
INAF - Osservatorio Astronomico di Capodimonte, Salita Moiariello 16, 80131 Napoli, Italy
    \and
Dipartimento di Fisica e Astronomia “A. Righi”, Alma Mater Studiorum Università di Bologna, via Gobetti 93/2, 40129 Bologna, Italy
   \and
    Zentrum für Astronomie, Universität Heidelberg, Philosophenweg 12, 69120 Heidelberg, Germany \\ 
    e-mail: \texttt{gianluca.castignani@inaf.it}, \, \texttt{rosa.calvi@inaf.it}, \, \texttt{greta.toni4@unibo.it}
}

\date{Received 17 December 2026}

\abstract
{Little red dots (LRDs) {are}  an emerging class of high-redshift compact objects with debated large-scale environments. We perform the first systematic search for distant protoclusters around 
38 spectroscopically confirmed LRDs at $2.9\lesssim z_{\rm spec}\lesssim10.4$ in  COSMOS-Web: (i) we apply the  Poisson Probability Method (PPM) to the COSMOS2025 photometric catalogue,  and (ii) we identify spectroscopic systems through an 
LRD-centred search using the COSMOS spectroscopic compilation. We find that 23 of the 38 LRDs ($61^{+7}_{-8}\%$) are associated with photometric overdensities with radii of 0.3--0.9\,pMpc, and are offset from their peaks by 0.1--0.8\,pMpc. The spectroscopic analysis reveals 13 group-scale haloes ($M_{200}\simeq10^{13}~M_\odot$) hosting 16 LRDs.
To place these findings in a broader context, we examine the spatial distribution of LRDs with respect to known large-scale structures in the field.
Only four LRDs lie in the centre of a known structure, while 16 are located in the outskirts. 
Notably, the two LRDs at $z\simeq2.9$ reside in galaxy groups along a $\simeq13$\,pMpc-long filament. Other spatial associations of LRDs, extending over $\simeq1$--6\,pMpc,  are found at $z\simeq4.6$, 5.1, and 7. The environments identified here may favour gas accretion and black hole growth. Indeed, the inferred halo masses of the LRD systems fall within the regime where cold filamentary streams are expected to penetrate the hot halo gas 
and fuel star formation. In line with this picture, the narrow Ly$\alpha$  emission detected in four LRDs implies star formation rates of 
$\sim10$--$100\,M_\odot\,{\rm yr}^{-1}$ in their host galaxies. Interestingly, the LRDs also accrete efficiently  (median $\log\lambda_{\rm Edd}\simeq-0.9$), with those associated 
with overdensities exhibiting $\simeq1.5$--1.7 times higher  median Eddington ratios than the others.
Altogether, our results suggest  that LRDs preferentially inhabit group-scale haloes embedded within the complex  filamentary network of protoclusters. Such environments may promote rapid black hole growth through 
an efficient supply of cold gas and galaxy interactions. Our PPM analysis additionally 
reveals eleven high-significance (3.2--7.4$\sigma$) 
protocluster candidates at $2.5\leq z\leq10.9$ along 
LRDs' lines of sight.  The overdensities identified in this work are excellent targets for spectroscopic follow-up observations.}

   
\maketitle

\section{Introduction}
One of the most intriguing results of the first years of the James Webb Space Telescope (JWST) has been the discovery of a large population of compact, red sources known as \textit{Little Red Dots} \citep[LRDs;][]{labbe2023,kocevski2023,matthee2024,greene2024}. Their spectral energy distributions (SEDs) show a characteristic V shape, with a flat-to-blue rest-frame UV continuum and a steep, red optical continuum turning over near the Balmer limit \citep{setton2024,Kocevski25,hviding2025}. They are point-like or barely resolved, with sizes of at most a few hundred parsecs \citep{kokorev2024,perezgonzalez2024,baggen2024}, and many show broad Balmer lines \citep[$\gtrsim1000$--$4000$\,km\,s$^{-1}$; ][]{matthee2024,greene2024}.

LRDs are remarkably common. Samples of several hundred objects, drawn from various JWST extragalactic fields \citep{kokorev2024,Kocevski25}, including COSMOS-Web \citep[e.g.][]{Akins25b}, imply number densities of $\sim10^{-5}$--$10^{-4}$\,cMpc$^{-3}$ at $4\lesssim z\lesssim8$, one to two orders of magnitude above the extrapolated quasar luminosity function \citep{matthee2024,greene2024}. Their abundance drops by 1--2\,dex by $z\sim2$, with only a handful of low-redshift analogues known \citep{Kocevski25,inayoshi2025,ma2025,lin2025}, so LRDs are largely confined to the first $\sim1.5$\,Gyr.
 
Their physical nature remains debated. The broad lines suggest accreting supermassive black holes (SMBHs) that, under standard virial calibrations, are overmassive relative to their hosts by 1--2 orders of magnitude \citep{Pacucci23,maiolino2024}. Yet, unlike typical active galactic nuclei (AGN), LRDs are almost universally X-ray weak, lack hot-dust emission and show little variability \citep{ananna2024,yue2024,williams2024,setton2025,zhang2025}. This has motivated stellar interpretations as compact dusty starbursts or dense stellar systems \citep{perezgonzalez2024,baggen2024}. Alternatively, Balmer breaks too strong for evolved stars, together with Balmer and He\,I absorption, point to a black hole embedded in a dense, largely dust-free gas envelope that reprocesses its emission \citep{inayoshi_maiolino2025,ji2025,naidu2025,degraaff2025}. Electron scattering in this envelope may also broaden the lines, lowering the inferred black hole masses by up to two orders of magnitude \citep{rusakov2026}. These \textit{black hole star} scenarios have renewed interest in black hole seeding \citep{ReganVolonteri2024,inayoshi2025,roberts2025}.
 
Because some internal properties are degenerate, LRDs' large-scale environment offers a complementary and largely independent probe. 
First, it tests whether LRDs are obscured counterparts of UV-luminous quasars, which reside in haloes of $\sim10^{12}$--$10^{13}\,M_\odot$ at $z\sim6$ \citep{eilers2024,pizzati2024}, or overmassive black holes in ordinary low-mass galaxies \citep{arita2025,matthee2025}. Second, combined with the number density, the host halo mass constrains the duty cycle of the LRD phase \citep{pizzati2025,arita2025}. Third, environment may itself regulate black hole formation and growth. Direct-collapse seeds require pristine haloes irradiated by star-forming neighbours in overdense regions \citep{visbal2014,regan2017,wise2019}, and different seeding channels should leave distinct clustering signatures \citep{wang2026,roberts2025}. Interactions can also trigger rapid, obscured accretion \citep[e.g.][]{hopkins2008}, so environment may govern both the onset and the end of the LRD phase \citep{Merida2025,Merida2026}.
 
The most extreme early environments are protoclusters, the progenitors of present-day galaxy clusters, which span $\sim10$--$40$\,cMpc at $z\gtrsim2$ \citep{muldrew2015,overzier2016}. Their cores assemble early and already host massive, sometimes quiescent galaxies, whereas their outskirts are dominated by gas-rich, star-forming systems \citep[e.g.][]{shimakawa_mahalo_2018,toni_cosmos-web_2025,morishita2025,witten2026,toni_cosmos-web_2026}. Protoclusters host $\sim20$--$50$\% of the cosmic star formation at $z\gtrsim2$ \citep{chiang2017} and show enhanced AGN fractions \citep{lehmer2009}. They therefore combine the conditions invoked for both heavy-seed formation and obscured black hole growth. The location of LRDs within the complex filamentary structure of the cosmic web \citep[e.g.][]{Taamoli2024, Taamoli2026, Hatamnia2026} and protoclusters in particular, from cores to outskirts and filaments, is thus a powerful test of competing scenarios of LRD formation and evolution. However, the wide range of overdensities found around high-$z$ quasars shows that such tests require carefully matched control samples \citep[e.g.][]{mignoli2020,eilers2024}.

Observational constraints on LRD environments do not yet agree. Several studies find LRDs to be more isolated than coeval galaxies or preferentially located in underdense regions \citep{carranzaescudero2025,zhang2026}. \citet{zhang2026} further found that this preference evolves with redshift: LRDs occupy underdense regions at $z>4$ but reach environments typical of coeval galaxies by $z\simeq3.5$. \citet{lin2026} found no preference for dense environments among low-luminosity AGN in GOODS-N. Clustering analyses give halo masses of $\simeq10^{11.2-11.7}~M_\odot$ for LRDs associated with broad-line AGN at $z\sim5$--$6$, an order of magnitude below those of luminous quasars \citep{arita2025,lin2026}, consistent with forecasts \citep{pizzati2025}. Other LRDs, however, lie in modest overdensities or compact groups (\citealt{matthee2025,Merida2026}; see also \citealt{rinaldi2025}). Some appear to anchor rich structures, such as a $z=4.47$ LRD within an overdensity of $\sim40$ galaxies \citep{labbe2024} and a $z=7.3$ LRD with a quasar-like cross-correlation length \citep{Schindler25, Schindler2026}. At the extreme, eleven LRD-like ultra-red sources crowd the central $\sim90$\,kpc of the $z=4.3$ protocluster SPT2349$-$56 \citep{chapman2026}. By contrast, a confirmed LRD at $z=5.84$ lies just outside two $z\approx5.7$ protoclusters in Abell\,2744 and appears isolated \citep{morishita2025}. On kiloparsec scales, dual LRDs and companions suggest excess small-scale clustering \citep{tanaka2026,Merida2025,Merida2026}. {In a recent study, by comparing protocluster and field galaxies, \citet{Guia2026} found no detectable dependence on large-scale environment for the fraction of LRDs among H$\alpha$-emitting galaxies.}
 
Altogether, these studies 
adopt different LRD definitions, tracers, density estimators and scales. They also rely on small samples, mostly photometric, in fields highly sensitive to cosmic variance.  
None has systematically placed LRDs within protocluster structures, distinguishing cores from outskirts and filaments. It therefore remains unclear whether LRDs avoid dense environments, prefer protocluster peaks or peripheries, or change environment with cosmic time \citep{zhang2026}. A homogeneous environmental study of spectroscopically confirmed LRDs over a large contiguous area is still lacking. 

In this paper, we address this gap by carrying out {the first} systematic characterisation of the {megaparsec-scale} environments of LRDs, {and we link their properties with those of their SMBHs. More specifically,} we search for galaxy overdensities associated with LRDs and investigate their location within these structures, aiming to provide new observational constraints on the environments in which these enigmatic sources emerge
and evolve.

The paper is organised as follows. Section~\ref{sec:data} describes the photometric galaxy catalogue and the selection of spectroscopically confirmed LRDs, whose main properties are presented in Sect.~\ref{sec:bh_properties}. Section~\ref{sec:ppm_main} describes the search for photometric overdensities with the Poisson Probability Method, and Sect.~\ref{sec:fof} their spectroscopic assessment. 
In Sect.~\ref{sec:serendipitous_overdensities} we report serendipitous high-significance overdensities detected along the line of sight of the LRDs. In Sect.~\ref{sec:literature_structures} we cross-match the LRDs with known overdensities in COSMOS. We discuss our results in Sect.~\ref{sec:discussion} and summarise our conclusions in Sect.~\ref{sec:conclusions}. Throughout, we assume a flat $\Lambda$CDM cosmology with $H_0=70$\,km\,s$^{-1}$\,Mpc$^{-1}$, $\Omega_\mathrm{m}=0.3$ and $\Omega_\Lambda=0.7$.

\begin{table*}
\centering
\footnotesize
\setlength{\tabcolsep}{5pt}
\renewcommand{\arraystretch}{1.1}
\caption{Identifiers, coordinates and redshifts of the selected LRD sample.}
\label{tab:coords}
\begin{tabular}{lllcccl}
\hline\hline
Name & ID$_{\rm ref}$ & ID$_{\rm C25}$ & R.A. & Dec. & $z_{\rm spec}$ & Reference \\
 & & & (J2000) & (J2000) & & \\
(1) & (2) & (3) & (4) & (5) & (6) & (7) \\
\hline
LRD\,1           & Forge\,I                   & 10133  & 09:59:30.28 & +02:10:00.1 & 2.868                      & \citet{Fu26} \\
LRD\,2           & Forge\,II                  & 575522 & 09:59:34.07 & +02:17:06.3 & 2.925                      & \citet{Fu26,Li26} \\
LRD\,3           & 58018                      & 684026 & 10:00:34.67 & +02:20:39.8 & 3.926                      & \citet{deGraaff26} \\
LRD\,4           & 100652                     & 92455  & 10:00:36.85 & +02:06:05.6 & 4.371                      & \citet{Akins25b} \\
LRD\,5           & 3866                       & 650143 & 10:00:24.23 & +02:25:09.9 & 4.634                     & \citet{Kocevski25} \\
LRD\,6           & 30025                      & 662148 & 10:00:29.51 & +02:12:11.9 & 4.970                     & \citet{Kocevski25} \\
LRD\,7           & 3878                       & 467400 & 10:00:39.22 & +02:26:21.1 & 5.024                      & \citet{Lin26} \\
LRD\,8           & 27974                      & 434200 & 10:00:13.08 & +02:31:34.0 & 5.027                      & \citet{Lin26} \\
LRD\,9           & 24359                      & 391950 & 09:59:41.59 & +02:32:22.6 & 5.052                      & \citet{Lin26} \\
LRD\,10          & 20938                      & 425029 & 10:00:15.94 & +02:27:11.5 & 5.120                      & \citet{Lin26} \\
LRD\,11          & 12739                      & 389003 & 09:59:55.03 & +02:29:53.2 & 5.126                      & \citet{Lin26} \\
LRD\,12          & 25997                      & 390613 & 09:59:38.57 & +02:32:06.4 & 5.137                      & \citet{Lin26} \\
LRD\,13          & 65449                      & 703865 & 10:00:31.73 & +02:22:49.6 & 5.205                      & \citet{deGraaff26} \\
LRD\,14          & 16912                      & 433978 & 10:00:26.50 & +02:30:15.5 & 5.216                      & \citet{Lin26} \\
LRD\,15          & 23915                      & 605936 & 09:59:36.82 & +02:29:09.2 & 5.317                      & \citet{Lin26} \\
LRD\,16          & 17455                      & 396756 & 09:59:53.50 & +02:33:17.6 & 5.345                      & \citet{Lin26} \\
LRD\,17          & 4240                       & 423240 & 10:00:30.90 & +02:24:58.8 & 5.640                      & \citet{Kocevski25} \\
LRD\,18          & 346161                     & 297127 & 10:00:19.97 & +02:01:03.3 & 5.645                      & \citet{Akins25b} \\
LRD\,19          & 23756                      & 429806 & 10:00:16.02 & +02:29:22.9 & 5.686                      & \citet{Lin26} \\
LRD\,20          & 845096                     & 721988 & 10:01:09.72 & +02:15:13.5 & 5.712                      & \citet{Akins25b} \\
LRD\,21          & 345451                     & 296204 & 10:00:00.73 & +02:02:24.0 & 5.724                      & \citet{Akins25b} \\
LRD\,22          & 19661                      & 646093 & 10:00:12.89 & +02:24:20.9 & 5.760                      & \citet{Lin26} \\
LRD\,23          & 528253                     & 449062 & 10:00:44.63 & +02:34:51.6 & 5.916                      & \citet{Akins25b} \\
LRD\,24          & 78729                      & 470676 & 10:00:38.65 & +02:27:56.9 & 5.930                      & \citet{Kocevski25} \\
LRD\,25          & 18221                      & 645521 & 10:00:14.08 & +02:23:57.7 & 6.061                      & \citet{Lin26} \\
LRD\,26          & 756434                     & 642401 & 10:00:25.66 & +02:21:36.2 & 6.999                      & \citet{Akins25b,deGraaff26} \\
LRD\,27          & 10864                      & 684729 & 10:00:42.18 & +02:20:19.6 & 6.999                     & \citet{Kocevski25} \\
LRD\,28          & 7103                       & 689767 & 10:00:30.20 & +02:23:23.0 & 7.037                     & \citet{Kocevski25,Akins25a} \\
LRD\,29          & J100003.90$+$020734.2      & 49689  & 10:00:03.90 & +02:07:34.2 & 7.060                      & \citet{Taylor26} \\
LRD\,30          & 13211                      & 639392 & 10:00:23.76 & +02:20:37.0 & 7.145                     & \citet{Kocevski25} \\
LRD\,31          & J095918.44$+$021420.4      & 17338  & 09:59:18.44 & +02:14:20.4 & 7.510                      & \citet{Taylor26} \\
LRD\,32          & J100138.48$+$021912.1      & 543040 & 10:01:38.48 & +02:19:12.1 & 7.620                      & \citet{Taylor26} \\
LRD\,33          & 13852                      & 603373 & 09:59:48.34 & +02:26:55.7 & 7.646                      & \citet{Lin26,Taylor26} \\
LRD\,34          & J100120.74$+$021438.8      & 722917 & 10:01:20.74 & +02:14:38.8 & 8.140                      & \citet{Taylor26} \\
LRD\,35          & J095920.97$+$021329.8      & 15844  & 09:59:20.97 & +02:13:29.8 & 8.300                      & \citet{Taylor26} \\
LRD\,36          & J095940.19$+$021725.5      & 577470 & 09:59:40.19 & +02:17:25.5 & 8.960                      & \citet{Taylor26} \\
LRD\,37          & 822124                     & 678363 & 10:00:32.70 & +02:18:28.9 & 9.288                      & \citet{Akins25b,Taylor25,Taylor26} \\
LRD\,38$^{\star}$  & CW-LRD-z10                 & 426069     & 10:00:20.18 & +02:27:14.0 & 10.361                     & \citet{Tanaka25,Tanaka26} \\
\hline
\end{tabular}
\tablefoot{(1) LRD identifier adopted in this work; (2) identifier in the original reference listed in column~(7); (3) COSMOS2025 identifier; (4)--(5) coordinates; (6) spectroscopic redshift; (7) literature reference.}
\end{table*}

\section{Data}\label{sec:data}

\subsection{Photometric galaxy catalogue}
\label{sec:photo_catalog}

To investigate the galaxy environment around each LRD, we use a photometric redshift galaxy catalogue based on the most recent release for the COSMOS-Web field\footnote{publicly available at \url{https://cosmos2025.iap.fr}}, also known as COSMOS2025 \citep{shuntov_cosmos2025_2025}. The COSMOS-Web Survey \citep[PIs: Kartaltepe and Casey;][]{casey_cosmos-web_2023} extends the long-standing COSMOS legacy with a JWST Cycle 1 program covering around 0.54 deg$^2$. Observations were obtained with the NIRCam filters $F115W$, $F150W$, $F277W$, and $F444W$ \citep{franco_cosmos-web_2025}, reaching 5$\sigma$ point-source depth over 28 mag. In addition, a separate, non-contiguous portion of the field was also imaged with the MIRI $F770W$ filter \citep{harish_cosmos-web_2025}.

COSMOS2025 was developed to include these JWST observations and represents the latest release in the progression of COSMOS photometric catalogues, following previous releases \citep{ilbert_cosmos_2009, laigle_cosmos2015_2016,weaver_cosmos2020_2022}. It contains more than 784,000 detected sources. Source identification was performed on a point-spread-function(PSF)-homogenised $\chi^2$ detection image constructed from all NIRCam bands, with \texttt{SourceXtractor++} \citep{bertin_sourcextractor_2022} used to account for spatial variations in the PSF across the combined datasets. This methodology enables accurate source separation and benefits from the high angular resolution provided by JWST.

In the sample we selected for this study, photometric redshifts, together with the rest of the physical galaxy properties, were estimated using \textsc{LePhare} \citep{arnouts_measuring_2002, ilbert_accurate_2006}, with an expanded template library \citep{ilbert_evolution_2015}. Validation against high-quality spectroscopic redshifts demonstrates a photometric redshift precision of $\sim$ 0.01 for $m_{F444W}<23$, with catastrophic failure rates below 2\%. At fainter magnitudes ($26 < m_{F444W} < 28$), the precision remains better than 0.03 with a fraction of catastrophic outliers up to $\sim$10\%.

To ensure a robust environment characterization up to high redshift, the following cleaning criteria are applied: (1) we keep only galaxies with good \texttt{SourceXtractor++} model-based photometry (\texttt{warn\_flag = 0}); (2) we reject sources classified as stars, keeping only galaxies, including active galaxies (\texttt{type = 0} or \texttt{2}); (3) we reject sources falling within the JWST/NIRCam bright-star mask (\texttt{flag\_star = 0}); (4) we require the availability of photometric redshift and other \textsc{LePhare} physical parameters, including stellar mass. After applying these cleaning cuts, the resulting catalog contains 678,531 galaxies (solid grey line in Fig.\,\ref{fig:lrd_zhist}), which we use as the parent galaxy population against which we assess galaxy overdensities in the vicinity of our LRD sample.

\subsection{The LRD sample}
\label{sec:sample}
We assembled a sample of LRDs with spectroscopic redshifts
in the COSMOS-Web field, combining two complementary selections: photometrically selected LRDs with available spectroscopic redshifts, and LRDs identified through recent JWST spectroscopic observations.
{We started from the photometric catalogue of \citet{Akins25b}, who identified 434 LRDs through a colour--compactness selection ($m_{F277W}-m_{F444W}>1.5$, $C_{444}>0.5$) in the COSMOS-Web survey. We complemented this catalogue with the LRD candidates
identified in the PRIMER-COSMOS field \citep{Dunlop21}, included in the multi-field sample of 341 LRDs presented by \citet{Kocevski25}. PRIMER provides deeper JWST imaging
over a $\sim130\,{\rm arcmin}^2$ sub-region of COSMOS-Web, with an expanded filter set including $F090W$, $F200W$, $F356W$, $F410M$ and $F1800W$.}

{To identify spectroscopic counterparts to these photometrically selected LRDs, we used the COSMOS Spectroscopic Redshift Compilation by \citet{Khostovan26}\footnote{\url{https://github.com/cosmosastro/speczcompilation}}. This compilation collects spectroscopic redshift measurements obtained over approximately two decades, combining 138 individual observing programmes over a region of $\sim10\,{\rm deg}^2$ centred on the original $2\,{\rm deg}^2$ COSMOS field. It comprises 482\,579 redshift measurements for 266\,284 unique objects, extending up to $z\sim8$. At $z\gtrsim2$, the spectroscopic coverage is provided by large multi-object spectroscopic surveys, including 10K-DEIMOS \citep{hasinger_deimos_2018} and zCOSMOS \citep{lilly_zcosmos_2009}, complemented by near-infrared and integral-field spectroscopic programmes and dedicated follow-up observations of Ly$\alpha$ emitters and Lyman-break galaxies. At $z\gtrsim3.5$, many of the available redshifts are based on Ly$\alpha$ emission. The compilation does not include the recent JWST spectroscopic programmes from which part of our LRD sample is drawn (see below).}

{We selected objects with $z_{\rm spec}>2$ and a redshift confidence level
$\geq50\%$, allowing us to
maximise the spectroscopic sampling at high redshift. We retained the measurement with the highest confidence in case of multiple spectra for the same source, obtaining a sample of 8,180 galaxies. We then cross-matched the photometrically selected LRDs with the spectroscopic catalogue using a matching radius of $1^{\prime\prime}$, identifying spectroscopic counterparts for 7 LRDs from \citet{Akins25b} and 7 from \citet{Kocevski25}, yielding a total of 14 LRDs with spectroscopic redshifts.}

We supplemented this sample with LRDs identified spectroscopically with JWST in the same field. For these sources, we adopted the spectroscopic redshifts from the original studies, listed below:
\begin{itemize}
\vspace{-8pt}
\item the 13 broad-line AGN at $z=5$--8 identified by 
\citet{Lin26} through broad H$\alpha$ or H$\beta$ emission  in NIRCam slitless spectroscopy from the first 10\% of the  JWST Cycle~3 Treasury programme COSMOS-3D. These sources  were selected independently of their broad-band colours  and compactness.\\
\vspace{-8pt}
\item Forge\,I and Forge\,II, presented by \citet{Fu26},  with the latter corresponding to the source cid414 of  \citet{Li26}.\\
\vspace{-8pt}
\item The broad-H$\beta$ LRDs at $7<z<9.5$ identified by  \citet{Taylor26} from JWST/NIRSpec PRISM spectroscopy.  Eight of these sources lie in the field, two of which were already included in our sample, yielding six additional  LRDs.\\
\vspace{-8pt}
\item The LRDs identified by \citet{deGraaff26} from 
JWST/NIRSpec PRISM observations obtained as part of the  COSMOS-Web transient programme (GO-6585). Three sources lie in the field, one of which was already included  in our sample, yielding two additional LRDs.\\
\vspace{-8pt}
\item CW-LRD-z10, initially selected as a $z>10$ LRD 
candidate from its NIRCam--MIRI colours by \citet{Tanaka25}  and subsequently spectroscopically confirmed at  $z_{\rm spec}=10.361$ with JWST/NIRSpec PRISM as part of  the EMBER programme (GO-7076) by \citet{Tanaka26}.  Its redshift is based on the Ly$\alpha$ break and tentative  C\,{\sc iv} and [O\,{\sc iii}]\,$\lambda4363$ emission.  At this redshift, the broad Balmer lines fall outside the  NIRSpec wavelength coverage, and the source is classified 
as an LRD candidate on the basis of its V-shaped spectrum.\\
\end{itemize}
\vspace{-8pt}
{Table~\ref{tab:coords} lists our final sample of 38 LRDs 
spanning $2.9\lesssim z_{\rm spec}\lesssim10.4$, ordered by 
spectroscopic redshift, together with their identifiers 
in the original studies and in the COSMOS2025 catalogue 
\citep{shuntov_cosmos2025_2025}. The sample comprises 14 
photometrically selected LRDs with spectroscopic counterparts 
in the compilation of \citet{Khostovan26} and 24 
spectroscopically selected sources. For sources in common between different 
studies, the reported redshifts agree within 
$\delta z\leq0.008$.\footnote{We excluded one LRD (ID 229605) from 
\citet{Akins25b} at $z_{\rm spec}=2.198$, as JWST imaging 
reveals an extended, UV-bright galaxy $\simeq1''$ away, 
likely responsible for the ground-based spectroscopic 
redshift, whereas photometric redshift 
is greater than 6.5. Additionally, the spectroscopic 
counterpart of LRD\,23 is offset by $\sim0.6''$ and may 
coincide with a companion. We retained this source in our 
sample because the LRD and its neighbouring galaxies may 
lie at the same redshift (see Appendix~\ref{app:morphology}).}
Figure~\ref{fig:lrd_zhist} compares the redshift distribution 
of our sample with those of the COSMOS spectroscopic 
compilation and the cleaned COSMOS-Web photometric catalogue 
(Sect.~\ref{sec:photo_catalog}). While the number of available 
spectroscopic redshifts decreases steeply above $z\sim3$, 
18 of the 38 LRDs lie at $5<z_{\rm spec}<6$ and 11 at 
$z_{\rm spec}>7$. Their environments are therefore much 
more sparsely sampled by spectroscopy than by photometry. 
Moreover, the heterogeneous target selections, depths, 
and footprints of the spectroscopic programmes result in 
highly non-uniform spatial sampling, with the fraction 
of photometric galaxies having spectroscopic redshifts 
varying by more than an order of magnitude across the 
region occupied by the LRDs (see Sect.~\ref{sec:fof}).}

\begin{figure}
\centering
\includegraphics[width=\columnwidth]{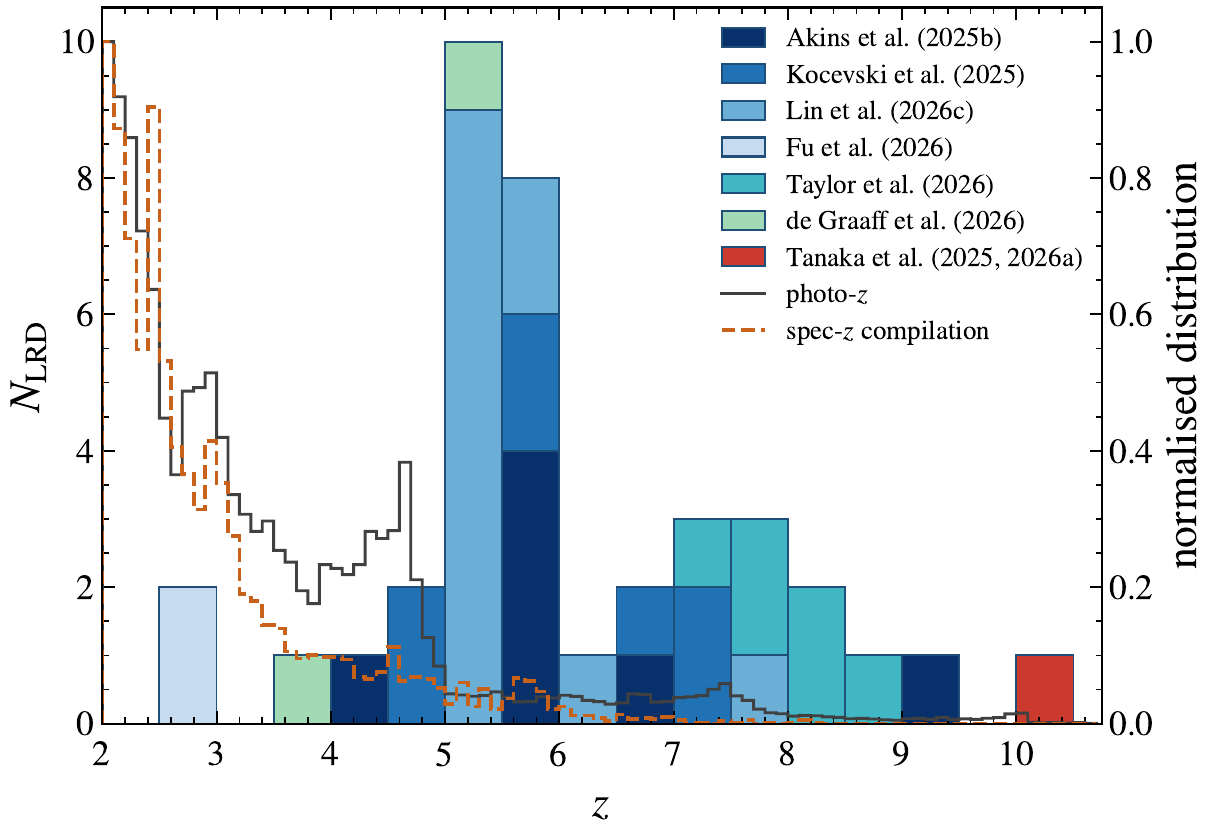}
\caption{Spectroscopic redshift distribution of the LRDs (filled histogram). For 
comparison, the normalised photometric and spectroscopic redshift 
distributions of the COSMOS-Web catalogues are shown as solid grey and 
dashed orange lines, respectively.}
\label{fig:lrd_zhist}
\end{figure}

\section{Black hole and host galaxy properties}
\label{sec:bh_properties}

{
The stellar masses, black hole masses, bolometric luminosities and Eddington ratios of the LRDs are listed in Table~\ref{tab:bh_properties}. In this section, we describe the methodology used to determine these physical quantities.

\subsection{Stellar masses}
\label{sec:mstar}

We gathered 
stellar mass estimates from three different approaches  
depending on the available data. 
For four LRDs, we adopted the values reported in the literature based on SED fitting at the spectroscopic redshift: LRDs~1 and 2 (Forge\,I and II; \citealt{Fu26}), LRD\,28 \citep{Akins25a}, and LRD\,37 \citep{Taylor25}. For the latter, the estimate is based on a joint fit to the NIRSpec spectrum and photometric data.
For 12 LRDs (LRDs~4, 10, 18, 19, 21, 22, 23, 25, 26, 27, 29 and 32), stellar masses are reported by \citet{Akins25b} and derived from galaxy-only SED fitting with \textsc{Bagpipes}.
{For another 19 LRDs, stellar masses are taken from the COSMOS2025 catalogue \citep{shuntov_cosmos2025_2025}, derived using \textsc{LePhare}. This group includes four sources also present in the \citet{Akins25b} catalogue (LRDs~20, 31, 33
and 36), for which the COSMOS2025 SED fits were performed at photometric redshifts closer to the spectroscopic values. 
No SED-based stellar mass is available for LRD\,11, whose photometry is contaminated by a foreground galaxy, or for LRD\,5 and LRD\,38, for which the galaxy-only SED fits are unreliable. For these three sources, we instead inferred the stellar masses from their black hole masses by inverting the
$M_{\rm BH}$--$M_\star$ relation of \citet{Pacucci23}, see also Sect.~\ref{sec:mbh}.}

Both the \citet{Akins25b} and the COSMOS2025 stellar masses are derived at the photometric redshift of the fit, which for LRDs can differ from the spectroscopic one. {To ensure consistency, we rescaled these masses to
the spectroscopic redshift $z_{\rm spec}$, assuming that stellar mass scales, to first order, with luminosity and therefore with the square of the luminosity distance.} {The absolute value of this correction is smaller than 0.15\,dex for most sources, but reaches 0.19--0.34\,dex for the seven LRDs with
$|z_{\rm phot}-z_{\rm spec}|/(1+z_{\rm spec})>0.15$ (LRDs~6, 9, 15, 24, 27, 29 and 36).}

{The resulting stellar masses span $\log(M_\star/M_\odot)\simeq8.0$--11.6, with a median of $\simeq9.8$.
However, these estimates are based on galaxy-dominated SED models, in which part of the rest-frame optical emission associated with the AGN may be attributed to the stellar component. The derived masses 
may thus have systematic uncertainties potentially larger than the statistical uncertainties reported in Table~\ref{tab:bh_properties}.}
The stellar masses in the sample rely on a \citet{Chabrier2003} or a \citet{kroupa_initial_2002} initial mass function (IMF). For these two IMFs, the resulting stellar masses
typically differ by $\simeq0.03$\,dex, hence negligible. Therefore, no IMF-rescaling is applied.

\subsection{Black hole masses}
\label{sec:mbh}
For 22 LRDs, black hole masses are single-epoch estimates from broad Balmer emission lines \citep[i.e. H$\alpha$, H$\beta$;][]{Akins25a,Taylor25,Taylor26,deGraaff26,Lin26}.
For LRDs~1 and 2 (Forge\,I and II), we adopt the masses of \citet{Fu26}, derived from the Paschen lines and the rest-frame 1\,$\mu$m continuum luminosity with the relation of \citet{Landt2013}. 
For LRD\,2, the black hole mass is consistent with the independent estimate reported by \citet{Li26}.
Since all black hole masses are based on spectroscopic measurements, no redshift correction is required. 

For the 11 LRDs without available broad-line mass estimates
(LRDs~3, 4, 6, 13, 18, 20, 21, 23, 24, 27 and 30),
we inferred the black hole masses from their stellar masses, corrected to the spectroscopic redshifts (Sect.~\ref{sec:mstar}), 
using the $M_{\rm BH}$--$M_\star$ relation derived by
\citet{Pacucci23} for high-redshift broad-line AGN, which is in full agreement with the more recent relation independently derived by \citet{Jones2025} for high-$z$ LRDs.
The uncertainties were estimated by propagating the
stellar-mass errors and adding in quadrature the intrinsic
scatter of 0.83\,dex associated with the relation.
{The black hole masses of the remaining three LRDs (LRDs~5, 17 and 38) required a dedicated treatment and are discussed
separately in Appendix~\ref{app:extra_material}.}

Figure~\ref{fig:mbh_mstar} shows the black hole mass as a function of the stellar mass for our LRDs. 
The LRDs have $\log(M_{\rm BH}/M_\odot)\simeq6.1$--9.2. Considering only the 23 LRDs for which both quantities are independently measured\footnote{We excluded the LRDs with $M_{\rm BH}$ or $M_\star$ obtained from the
\citet{Pacucci23} relation, whose $M_{\rm BH}/M_\star$ ratios are fixed by construction.}, we find a mean black hole to stellar
mass ratio $\log(M_{\rm BH}/M_\star)=-2.30\pm0.16$ (median $-2.37$), with a dispersion of 0.75\,dex ($\simeq0.67$\,dex after
subtracting in quadrature the median measurement uncertainty of 0.32\,dex).}
This corresponds to
$M_{\rm BH}/M_\star\simeq0.5\%$, comparable to the values found for other LRDs and broad-line AGN at high redshift
\citep[e.g.][]{Pacucci23,Jones2025}. On average, these 
LRDs lie $0.47$\,dex below the \citet{Pacucci23} relation,
but well within its intrinsic scatter of 0.83\,dex, and all lie above the local
relation of broad-line AGN of \citet{Reines15}, by $1.30\pm0.16$\,dex on average. Our LRDs therefore host black holes that are overmassive with respect to
their host galaxies compared to local AGN, as typically found for the broad-line AGN discovered by JWST at high
redshift.

\subsection{Bolometric luminosities and Eddington ratios}
\label{sec:lbol_edd}
We estimated the bolometric luminosities, whenever possible, from the monochromatic
continuum luminosity at rest-frame 5100\,\AA, adopting
$L_{\rm bol}=5\,L_{5100}$ \citep[e.g.][]{Greene2026}. Depending on the available data, $L_{5100}$ was obtained as follows:
\vspace{-8pt}
{\begin{itemize}
\item from the NIRSpec spectra, for the LRDs of \citet{Taylor26} (LRDs~29, 31, 32 and 34--37), using the broad-H$\beta$ flux and
rest-frame equivalent width listed in their table to obtain the continuum luminosity under H$\beta$, and for those of
\citet{deGraaff26} (LRDs~3, 13 and 26), whose $L_{5100}$ is measured directly from the PRISM spectra.\\
\vspace{-8pt}
\item From the $F444W$ photometry at the spectroscopic redshift, for the LRDs of \citet{Kocevski25} (LRDs~5, 6, 17, 24, 27 and 30)
and of \citet{Lin26} (LRDs~7--12, 14--16, 19, 22, 25 and 33). We used the $F444W$ flux corrected for the contribution of the
emission lines, which is substantial since H$\alpha$ falls within the filter at these redshifts, 
and extrapolated it to
rest-frame 5100\,\AA\ adopting the optical continuum slope $\beta_{\rm opt}$ ($f_\lambda\propto\lambda^{\beta_{\rm opt}}$).\\
\vspace{-8pt}
\item By interpolating with a power law between the $F444W$ and $F770W$ fluxes of \citet{Tanaka25}, for LRD\,38.
\end{itemize}
\vspace{-8pt}
For the remaining LRDs, we adopted literature values: for LRDs~1 and 2, the bolometric luminosities of \citet{Fu26}, obtained by
integrating the SED of the central point source; for
LRD\,28, the value of \citet{Akins25a}, from the rest-frame 3000\,\AA\ continuum; and for LRDs~4, 18, 20, 21 and 23, the
luminosities of the QSO-model SED fits of \citet{Akins25b}, rescaled to the spectroscopic redshift as in
Sect.~\ref{sec:mstar}, with a negligible correction of $\leq0.03$\,dex.

For all LRDs, the Eddington ratio is defined as $\lambda_{\rm Edd}=L_{\rm bol}/L_{\rm Edd}$, with
$L_{\rm Edd}=1.26\times10^{38}\,(M_{\rm BH}/M_\odot)\,{\rm erg\,s^{-1}}$, and its uncertainty combines those on $L_{\rm bol}$ and
$M_{\rm BH}$. The LRDs span $-2.3\lesssim\log\lambda_{\rm Edd}\lesssim0.4$, with a median value of $\log\lambda_{\rm Edd}=-0.90$, as typically found for type 1 radio-loud AGN and LRDs,
but lower than the ratios of type 2 quasars \citep[e.g.][]{Castignani2013,Kong_Ho2018,Poitevineau2023,Juodzbalis2026}.

\begin{table*}
\centering
\footnotesize
\setlength{\tabcolsep}{3pt}
\renewcommand{\arraystretch}{1.22}
\setlength{\tabcolsep}{5pt}
\caption{Black hole and host-galaxy properties of the LRD sample. All quantities refer to the spectroscopic redshift of
Table~\ref{tab:coords}.}
\label{tab:bh_properties}
\begin{tabular}{lccccccc}
\hline\hline
Name & $\log M_{\rm BH}$ & $M_{\rm BH}$ estimator & $\log L_{\rm bol}$ & $L_{\rm bol}$ estimator & $\log\lambda_{\rm Edd}$ & $\log M_\star$ & $\log(M_{\rm BH}/M_\star)$ \\
 & ($M_\odot$) & & (erg\,s$^{-1}$) & & & ($M_\odot$) & \\
(1) & (2) & (3) & (4) & (5) & (6) & (7) & (8) \\
\hline
LRD\,1 & $8.57^{+0.21}_{-0.21}$ & Paschen & $45.89^{+0.10}_{-0.10}$ & QSO model & $-0.78^{+0.23}_{-0.23}$ & $9.40^{+0.18}_{-0.18}$ & $-0.83^{+0.28}_{-0.28}$ \\
LRD\,2 & $8.99^{+0.22}_{-0.22}$ & Paschen & $46.47^{+0.14}_{-0.14}$ & QSO model & $-0.62^{+0.26}_{-0.26}$ & $10.28^{+0.16}_{-0.16}$ & $-1.29^{+0.27}_{-0.27}$ \\
LRD\,3 & $8.24^{+0.83}_{-0.83}$ & $M_{\rm BH}$--$M_\star$ & $44.44^{+0.003}_{-0.002}$ & $5\,L_{5100}$ (spectrum) & $-1.91^{+0.83}_{-0.83}$ & $10.07^{+0.03}_{-0.03}$ & $-1.83^{+0.83}_{-0.83}$ \\
LRD\,4 & $9.23^{+0.84}_{-0.84}$ & $M_{\rm BH}$--$M_\star$ & $47.04^{+0.21}_{-0.22}$ & QSO model & $-0.30^{+0.87}_{-0.87}$ & $11.00^{+0.12}_{-0.12}$ & $-1.77^{+0.85}_{-0.85}$ \\
LRD\,5 & $8.75^{+0.08}_{-0.08}$ & C\,{\sc iv}  & $46.32^{+0.004}_{-0.004}$ & $F444W$ & $-0.53^{+0.08}_{-0.08}$ & $10.55^{+0.79}_{-0.79}$ & $-1.80^{+0.78}_{-0.78}$ \\
LRD\,6 & $7.47^{+0.84}_{-0.83}$ & $M_{\rm BH}$--$M_\star$ & $44.33^{+0.004}_{-0.004}$ & $F444W$ & $-1.24^{+0.83}_{-0.84}$ & $9.34^{+0.10}_{-0.05}$ & $-1.87^{+0.84}_{-0.84}$ \\
LRD\,7 & $7.21^{+0.26}_{-0.25}$ & H$\alpha$  & $44.15^{+0.03}_{-0.03}$ & $F444W$ & $-1.16^{+0.25}_{-0.26}$ & $9.48^{+0.03}_{-0.03}$ & $-2.27^{+0.26}_{-0.25}$ \\
LRD\,8 & $7.53^{+0.19}_{-0.18}$ & H$\alpha$  & $44.61^{+0.02}_{-0.02}$ & $F444W$ & $-1.02^{+0.18}_{-0.19}$ & $10.66^{+0.03}_{-0.03}$ & $-3.13^{+0.19}_{-0.18}$ \\
LRD\,9 & $7.58^{+0.39}_{-0.35}$ & H$\alpha$  & $44.09^{+0.03}_{-0.03}$ & $F444W$ & $-1.59^{+0.35}_{-0.39}$ & $10.17^{+0.24}_{-0.29}$ & $-2.59^{+0.49}_{-0.42}$ \\
LRD\,10 & $8.09^{+0.45}_{-0.38}$ & H$\alpha$  & $44.10^{+0.04}_{-0.04}$ & $F444W$ & $-2.09^{+0.38}_{-0.45}$ & $9.85^{+0.33}_{-0.23}$ & $-1.76^{+0.51}_{-0.50}$ \\
LRD\,11 & $7.45^{+0.25}_{-0.24}$ & H$\alpha$  & $44.35^{+0.03}_{-0.03}$ & $F444W$ & $-1.20^{+0.24}_{-0.25}$ & $9.32^{+0.82}_{-0.82}$ & $-1.87^{+0.78}_{-0.78}$ \\
LRD\,12 & $6.86^{+0.25}_{-0.23}$ & H$\alpha$  & $44.21^{+0.03}_{-0.03}$ & $F444W$ & $-0.75^{+0.23}_{-0.25}$ & $9.38^{+0.27}_{-0.05}$ & $-2.52^{+0.26}_{-0.35}$ \\
LRD\,13 & $7.57^{+0.87}_{-0.86}$ & $M_{\rm BH}$--$M_\star$ & $43.39^{+0.10}_{-0.09}$ & $5\,L_{5100}$ (spectrum) & $-2.28^{+0.87}_{-0.88}$ & $9.43^{+0.25}_{-0.23}$ & $-1.86^{+0.90}_{-0.90}$ \\
LRD\,14 & $6.83^{+0.28}_{-0.27}$ & H$\alpha$  & $44.22^{+0.02}_{-0.02}$ & $F444W$ & $-0.71^{+0.27}_{-0.28}$ & $10.14^{+0.21}_{-0.26}$ & $-3.31^{+0.39}_{-0.34}$ \\
LRD\,15 & $7.94^{+0.23}_{-0.21}$ & H$\alpha$  & $44.19^{+0.02}_{-0.02}$ & $F444W$ & $-1.86^{+0.21}_{-0.23}$ & $9.82^{+0.06}_{-0.15}$ & $-1.88^{+0.28}_{-0.22}$ \\
LRD\,16 & $7.03^{+0.26}_{-0.25}$ & H$\alpha$  & $44.28^{+0.03}_{-0.03}$ & $F444W$ & $-0.85^{+0.25}_{-0.26}$ & $10.27^{+0.25}_{-0.30}$ & $-3.24^{+0.40}_{-0.35}$ \\
LRD\,17 & $6.08^{+0.83}_{-0.83}$ & $M_{\rm BH}$--$M_\star$ & $44.32^{+0.004}_{-0.004}$ & $F444W$ & $+0.13^{+0.83}_{-0.83}$ & $8.03^{+0.04}_{-0.04}$ & $-1.95^{+0.83}_{-0.83}$ \\
LRD\,18 & $8.89^{+0.86}_{-0.86}$ & $M_{\rm BH}$--$M_\star$ & $46.20^{+0.26}_{-0.23}$ & QSO model & $-0.79^{+0.90}_{-0.90}$ & $10.68^{+0.23}_{-0.23}$ & $-1.79^{+0.90}_{-0.90}$ \\
LRD\,19 & $6.99^{+0.25}_{-0.24}$ & H$\alpha$  & $44.25^{+0.02}_{-0.02}$ & $F444W$ & $-0.84^{+0.24}_{-0.25}$ & $10.39^{+0.34}_{-0.22}$ & $-3.40^{+0.33}_{-0.42}$ \\
LRD\,20 & $8.22^{+0.83}_{-0.83}$ & $M_{\rm BH}$--$M_\star$ & $46.71^{+0.07}_{-0.07}$ & QSO model & $+0.39^{+0.83}_{-0.83}$ & $10.05^{+0.03}_{-0.03}$ & $-1.83^{+0.83}_{-0.83}$ \\
LRD\,21 & $7.21^{+0.88}_{-0.86}$ & $M_{\rm BH}$--$M_\star$ & $45.59^{+0.16}_{-0.20}$ & QSO model & $+0.27^{+0.87}_{-0.90}$ & $9.10^{+0.26}_{-0.20}$ & $-1.88^{+0.90}_{-0.90}$ \\
LRD\,22 & $8.12^{+0.29}_{-0.27}$ & H$\alpha$  & $44.58^{+0.02}_{-0.02}$ & $F444W$ & $-1.64^{+0.27}_{-0.29}$ & $10.92^{+0.14}_{-0.17}$ & $-2.80^{+0.34}_{-0.30}$ \\
LRD\,23 & $8.75^{+0.89}_{-0.88}$ & $M_{\rm BH}$--$M_\star$ & $46.03^{+0.30}_{-0.23}$ & QSO model & $-0.82^{+0.93}_{-0.92}$ & $10.55^{+0.31}_{-0.28}$ & $-1.80^{+0.94}_{-0.93}$ \\
LRD\,24 & $7.62^{+0.88}_{-0.86}$ & $M_{\rm BH}$--$M_\star$ & $44.28^{+0.004}_{-0.004}$ & $F444W$ & $-1.44^{+0.86}_{-0.88}$ & $9.48^{+0.26}_{-0.20}$ & $-1.86^{+0.90}_{-0.90}$ \\
LRD\,25 & $8.07^{+0.26}_{-0.25}$ & H$\alpha$  & $44.99^{+0.01}_{-0.01}$ & $F444W$ & $-1.18^{+0.25}_{-0.26}$ & $11.55^{+0.17}_{-0.23}$ & $-3.48^{+0.35}_{-0.30}$ \\
LRD\,26 & $7.80^{+0.50}_{-0.50}$ & H$\alpha$  & $44.59^{+0.005}_{-0.004}$ & $5\,L_{5100}$ (spectrum) & $-1.31^{+0.50}_{-0.50}$ & $10.45^{+0.18}_{-0.20}$ & $-2.65^{+0.54}_{-0.53}$ \\
LRD\,27 & $7.76^{+0.84}_{-0.83}$ & $M_{\rm BH}$--$M_\star$ & $44.65^{+0.004}_{-0.004}$ & $F444W$ & $-1.21^{+0.83}_{-0.84}$ & $9.61^{+0.11}_{-0.05}$ & $-1.85^{+0.84}_{-0.84}$ \\
LRD\,28 & $7.28^{+0.27}_{-0.20}$ & H$\alpha$ & $45.10^{+0.20}_{-0.10}$ & 3000\,\AA\ cont. & $-0.28^{+0.28}_{-0.29}$ & $8.49^{+0.18}_{-0.17}$ & $-1.21^{+0.32}_{-0.27}$ \\
LRD\,29 & $7.39^{+0.11}_{-0.10}$ & H$\beta$ & $44.67^{+0.04}_{-0.04}$ & $5\,L_{5100}$ (spectrum) & $-0.82^{+0.11}_{-0.12}$ & $9.82^{+0.24}_{-0.16}$ & $-2.43^{+0.19}_{-0.26}$ \\
LRD\,30 & $8.55^{+0.83}_{-0.83}$ & $M_{\rm BH}$--$M_\star$ & $45.25^{+0.004}_{-0.004}$ & $F444W$ & $-1.40^{+0.83}_{-0.83}$ & $10.36^{+0.03}_{-0.04}$ & $-1.81^{+0.83}_{-0.83}$ \\
LRD\,31 & $7.51^{+0.15}_{-0.24}$ & H$\beta$  & $44.78^{+0.04}_{-0.04}$ & $5\,L_{5100}$ (spectrum) & $-0.83^{+0.24}_{-0.15}$ & $9.43^{+0.03}_{-0.03}$ & $-1.92^{+0.15}_{-0.24}$ \\
LRD\,32 & $7.47^{+0.28}_{-0.31}$ & H$\beta$  & $44.30^{+0.11}_{-0.11}$ & $5\,L_{5100}$ (spectrum) & $-1.27^{+0.33}_{-0.30}$ & $9.84^{+0.25}_{-0.32}$ & $-2.37^{+0.42}_{-0.40}$ \\
LRD\,33 & $8.60^{+0.35}_{-0.33}$ & H$\beta$ line & $45.35^{+0.01}_{-0.01}$ & $F444W$ & $-1.35^{+0.33}_{-0.35}$ & $10.25^{+0.03}_{-0.03}$ & $-1.65^{+0.35}_{-0.33}$ \\
LRD\,34 & $7.57^{+0.13}_{-0.13}$ & H$\beta$  & $44.83^{+0.08}_{-0.08}$ & $5\,L_{5100}$ (spectrum) & $-0.84^{+0.15}_{-0.15}$ & $9.84^{+0.19}_{-0.30}$ & $-2.27^{+0.33}_{-0.23}$ \\
LRD\,35 & $7.71^{+0.33}_{-0.43}$ & H$\beta$ & $44.64^{+0.14}_{-0.14}$ & $5\,L_{5100}$ (spectrum) & $-1.17^{+0.45}_{-0.36}$ & $9.57^{+0.14}_{-0.14}$ & $-1.86^{+0.36}_{-0.45}$ \\
LRD\,36 & $7.43^{+0.26}_{-0.30}$ & H$\beta$  & $44.67^{+0.13}_{-0.13}$ & $5\,L_{5100}$ (spectrum) & $-0.86^{+0.33}_{-0.29}$ & $10.22^{+0.17}_{-0.21}$ & $-2.79^{+0.34}_{-0.34}$ \\
LRD\,37 & $7.58^{+0.15}_{-0.15}$ & H$\beta$  & $44.74^{+0.06}_{-0.06}$ & $5\,L_{5100}$ (spectrum) & $-0.94^{+0.16}_{-0.16}$ & $8.90^{+0.10}_{-0.10}$ & $-1.32^{+0.18}_{-0.18}$ \\
LRD\,38 & $7.31^{+0.37}_{-0.37}$ & C\,{\sc iv}  & $44.59^{+0.02}_{-0.02}$ &  $F444W$ / $F770W$  & $-0.82^{+0.37}_{-0.37}$ & $9.19^{+0.86}_{-0.86}$ & $-1.88^{+0.78}_{-0.78}$ \\
\hline
\end{tabular}
\tablefoot{(1) LRD identifier (Table~\ref{tab:coords}); (2) black hole mass; (3) $M_{\rm BH}$ estimator;  (4) bolometric luminosity; (5) $L_{\rm bol}$ estimator; (6) Eddington ratio; (7) stellar mass; (8) black hole to stellar mass ratio.}
\end{table*}

\begin{figure}
\centering
\includegraphics[width=\columnwidth]{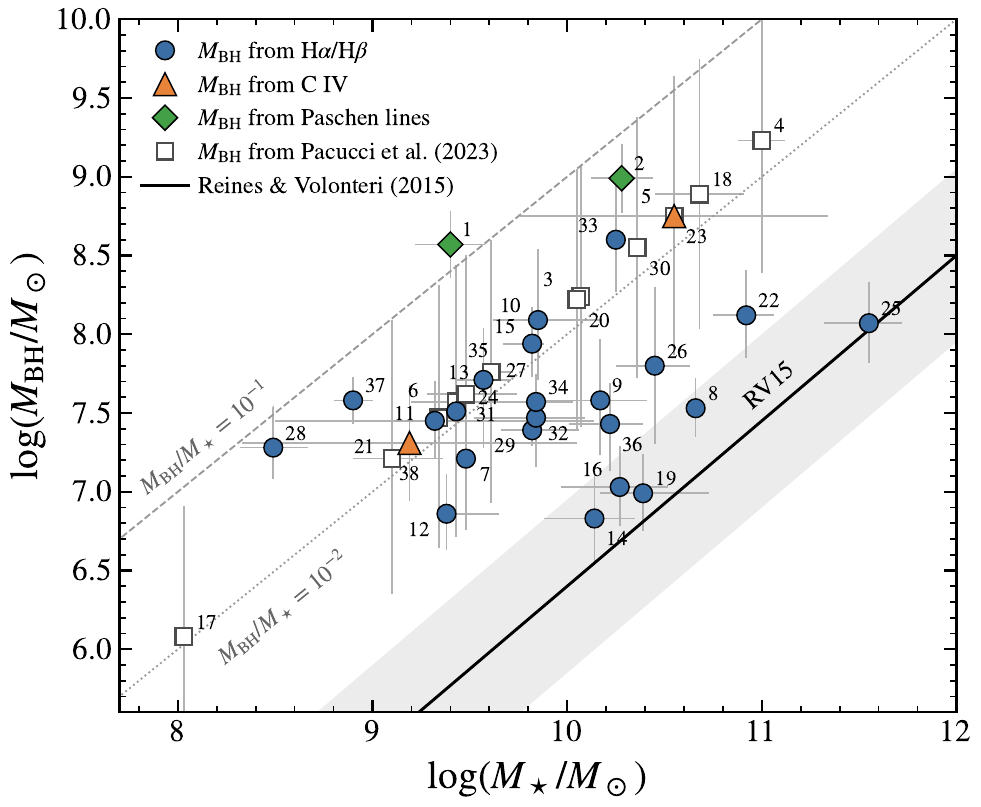}
\caption{Black hole mass versus stellar mass of the LRDs. 
The solid line and the shaded region show the local relation for broad-line AGN of \citet{Reines15} and its 0.55\,dex scatter.}
\label{fig:mbh_mstar}
\end{figure}

\section{Photometric overdensities around the LRDs}
\label{sec:ppm_main}

\subsection{The Poisson Probability Method (PPM)}
\label{sec:ppm}

We searched for megaparsec-scale galaxy overdensities around the LRDs with the well-established Poisson Probability Method \citep[PPM;][]{Castignani2014a} together with its
wavelet-based extension \citep{Castignani2019}. Given a target position on the
sky, the PPM looks for high-$z$, megaparsec-scale overdensities of galaxies along the corresponding line of sight. Small galaxy counts and shot noise are a major obstacle to overdensity searches at high redshift, especially for protoclusters. The PPM partially overcomes these limitations by anchoring the search to a robust positional prior and by accurately sampling the photometric redshift information of galaxies. This is achieved by adopting a simpler tessellation of the projected space, which is performed through concentric annuli centred on each target. 

Notable applications include the detection and characterisation of protoclusters in the field of radio galaxies, submillimetre galaxies (SMGs), and {\it Planck} sources in several surveys, including COSMOS \citep{Castignani2014b, Castignani2019, Deng2026},
GOODS-N \citep{Calvi23}, the VIDEO fields \citep{Galois2026}, and {\it Euclid}
\citep{Dusserre2026}. The main steps are summarised below.
\vspace{-8pt}
\begin{itemize}
\item \textit{Tessellation.} Around each LRD we define a central circle of radius
$60\arcsec$, surrounded by a sequence of contiguous annuli. Every region, the circle included, covers $3.14\,\mathrm{arcmin}^2$. At the redshifts of our LRDs,
the $60\arcsec$ radius translates into $\simeq 0.2$--$0.5$ pMpc\footnote{Throughout the paper, pMpc and cMpc denote physical and comoving megaparsecs, respectively.}.\\
\vspace{-8pt}
\item \textit{Number counts.} Within each region, we count the galaxies whose
photometric redshift falls in a window of width $\Delta z$ around a central
value $z_{\rm centroid}$, using the catalogue presented in
Sect.~\ref{sec:photo_catalog}. Both quantities are varied on regular grids:
$z_{\rm centroid}$ samples the redshift range of interest, while $\Delta z$
takes values comparable to the photometric redshift errors.\\
\vspace{-8pt}
\item \textit{Overdensity significance.} For every
$(z_{\rm centroid}, \Delta z)$ pair, the galaxy counts are translated into an overdensity estimate, defined by the Poisson significance at which the hypothesis of no clustering can be excluded at the LRD position. The mean density of the field is measured in a quadrilateral control area located inside the COSMOS-Web footprint.\\
\vspace{-8pt}
\item \textit{Masking.}
To account for inhomogeneities in the survey footprint (e.g. holoes due to
bright stars and their artefacts such as halos, spikes, and ghosts, extended
nearby galaxies, detector defects, and gaps or edges in the survey coverage),
we apply a mask defined on a \textsc{HEALPix} grid \citep{Gorski2005} with
$N_{\rm side} = 32768$ (pixel size $\simeq 6.4\arcsec$). After masking, the
effective area used to estimate the mean field density is
$0.348\,\mathrm{deg}^2$, namely $\simeq 5.9\%$ of the control region is masked.
The same masking technique is applied to the tessellation around each LRD.\\
\vspace{-8pt}
\item \textit{Peak finding.}
The PPM plots obtained in this way display the
overdensity signal as a function of redshift. To remove high-frequency
noise, we smooth them with a Gaussian filter of width $0.02$ in
redshift, a conservative choice that is comparable to or smaller than the
typical photometric redshift uncertainties.
We search for overdensities along the line of sight to each LRD at fixed
$\Delta z = 0.295$, a value that yields close to the highest overdensity
significance. For typical photometric redshift uncertainties of
$0.02\,(1+z)$ \citep{shuntov_cosmos2025_2025}, this window corresponds to a
$\sim (1.3$--$3.8)\,\sigma$ interval over the redshift
range covered by the LRDs.
With a fixed $\Delta z = 0.295$, we run a peak-finding algorithm grounded in
Morse theory on the PPM maps to locate the overdensities around the LRDs. In a
few cases, we used a narrower window, $\Delta z = 0.220$, instead. For each
overdensity, the algorithm returns its significance, its redshift
$z_{\rm ov}$, and its projected radius $\mathcal{R}_{\rm PPM}$, that is the
largest distance from the LRD at which the overdensity is still detected. We
further store $N_{\rm selected}$, the number of sources within
$\mathcal{R}_{\rm PPM}$ that make up the overdensity. Following
\citet{Castignani2014b, Castignani2019}, an overdensity is associated with an
LRD whenever their redshifts are consistent.\\
\vspace{-8pt}
\item \textit{Wavelet characterization.} As a final step, we follow
\citet{Castignani2019} and study the spatial structure of each overdensity
through a wavelet transform of the projected galaxy distribution. This
provides the offset $\theta_{\rm ov}$ between the LRD and the overdensity peak
identified by the wavelet analysis, as well as an independent size estimate,
$\mathcal{R}_{\rm ov}$, corresponding to the projected radius of the
wavelet-detected structure.
\end{itemize}

\subsection{Overdensities associated with the LRDs}

\label{sec:results}

We ran the PPM on the cleaned COSMOS-Web photometric catalogue described in Sect.\,\ref{sec:photo_catalog}. Out of the 38 LRDs of our sample, 23 ($61^{+7}_{-8}$\%)\footnote{Hereafter, uncertainties in the fraction are estimated using Binomial distribution \citep{Cameron2011}.} are associated with  PPM overdensities within
$|z_{\rm ov}-z_{\rm spec}|/(1+z_{\rm spec})<0.10$. 
Seven of these 23 overdensities are detected at $\geq3\sigma$ (LRDs~1, 2, 5, 7, 11, 15
and 21) and three at $\geq4\sigma$ (LRDs~1, 5 and 7). The overdensities span the full redshift range of the sample, from
$z_{\rm ov}=2.87$ (LRD\,2) to $z_{\rm ov}=10.09$ (LRD\,38). In four cases (LRDs~4, 6, 18 and 19), the overdensity is found only when
adopting the narrower slices, $\Delta z=0.220$, and we consider these overdensities altogether with the others. 
Table~\ref{tab:ppm_dz06} summarises the properties of the 23 overdensities, while Table~\ref{tab:ppm_dz06_far} lists the overdensities detected
along the line of sight of ten additional LRDs, but with larger redshift offsets ($0.10\leq|z_{\rm ov}-z_{\rm spec}|/(1+z_{\rm spec})<0.19$). 
The PPM plots and density maps of all the  overdensities associated with the LRDs are
shown in Fig.~\ref{fig:ppm_dm_a}.
Finally, for the remaining five LRDs (LRDs 8, 16, 25, 32 and 37), we detect no overdensity along the line of sight, or only overdensities at larger redshift separations, that is, $|z_{\rm ov}-z_{\rm spec}|/(1+z_{\rm spec})\geq0.19$.

\begin{figure}
    \centering
    \includegraphics[width=1.0\linewidth]{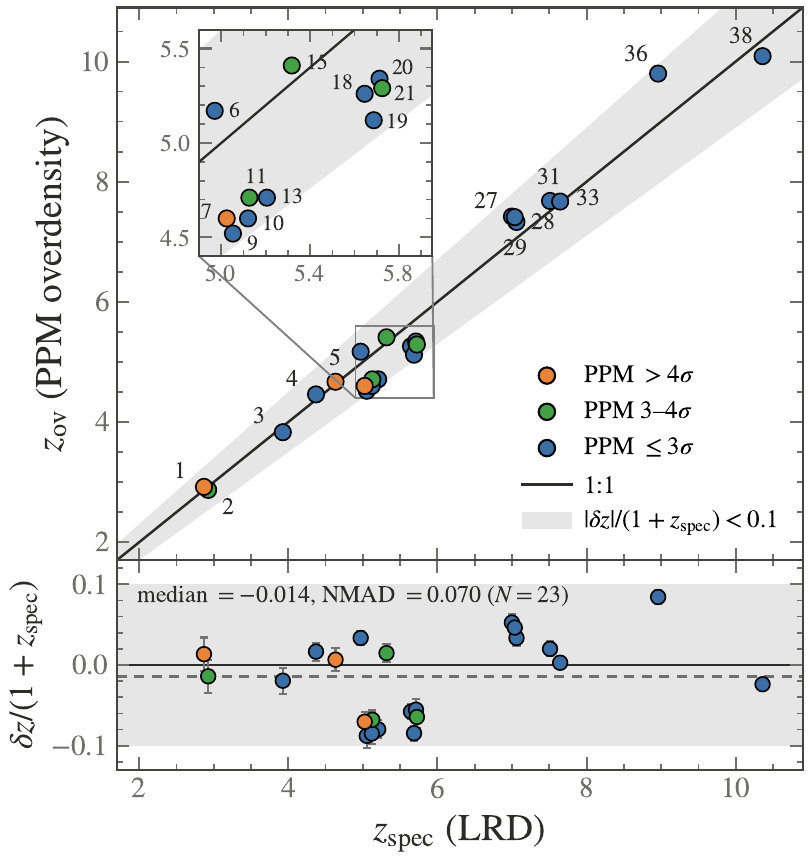}
    \caption{Redshift of the PPM overdensities associated with the LRDs, $z_{\rm ov}$, as a function of the spectroscopic redshift of the
LRDs, $z_{\rm spec}$, for the 23 overdensities with $|\delta z|/(1+z_{\rm spec})<0.1$ (Table~\ref{tab:ppm_dz06}). Symbols are colour-coded
according to the significance of the overdensity. The inset zooms on the region at $5<z_{\rm spec}<5.8$. \textit{Bottom panel}: residuals $\delta z/(1+z_{\rm spec})$, with
error bars given by the uncertainty on $z_{\rm ov}$; the dashed line marks the median residual.}
    \label{fig:zppm}
\end{figure}

\subsection{Overdensity redshift accuracy}
\label{sec:ppm_zacc}

In Fig.~\ref{fig:zppm} we compare the spectroscopic redshifts of the LRDs with those of the 23 associated overdensities. We also display the relevant residuals. We find a mean offset $\langle\delta z/(1+z_{\rm spec})\rangle=-0.017$, with $\delta z = z_{\rm ov}-z_{\rm spec}$, a median of  $-0.014$, a normalised median
absolute deviation (NMAD) equal to 0.070, and a dispersion $\sigma[\delta z /(1+z_{\rm spec})]=0.052$, hence comparable
to the accuracy obtained with the PPM for the overdensities around SMGs ($\sigma=0.043$; \citealt{Calvi23}) or around radio galaxies in the VIDEO fields \citep[$\sigma\lesssim0.05$;][]{Galois2026}, and similar to the typical photometric redshift accuracy of distant galaxies.

Interestingly, for LRDs~7, 9, 10, 11 and 13 we find overdensities that lie at $z_{\rm ov}\simeq4.5$--4.7, that is, with redshift separations $\delta z/(1+z_{\rm spec})\simeq-0.07$ to $-0.09$. These overdensities may belong to the same foreground large scale structure at redshift $\simeq4.6$ which may include also LRD~5. We further discuss it in Sect.~\ref{sec:high-z}. Altogether, the association of the PPM overdensities with the above mentioned LRDs may be uncertain.

\begin{figure}
\centering
\includegraphics[width=\columnwidth]{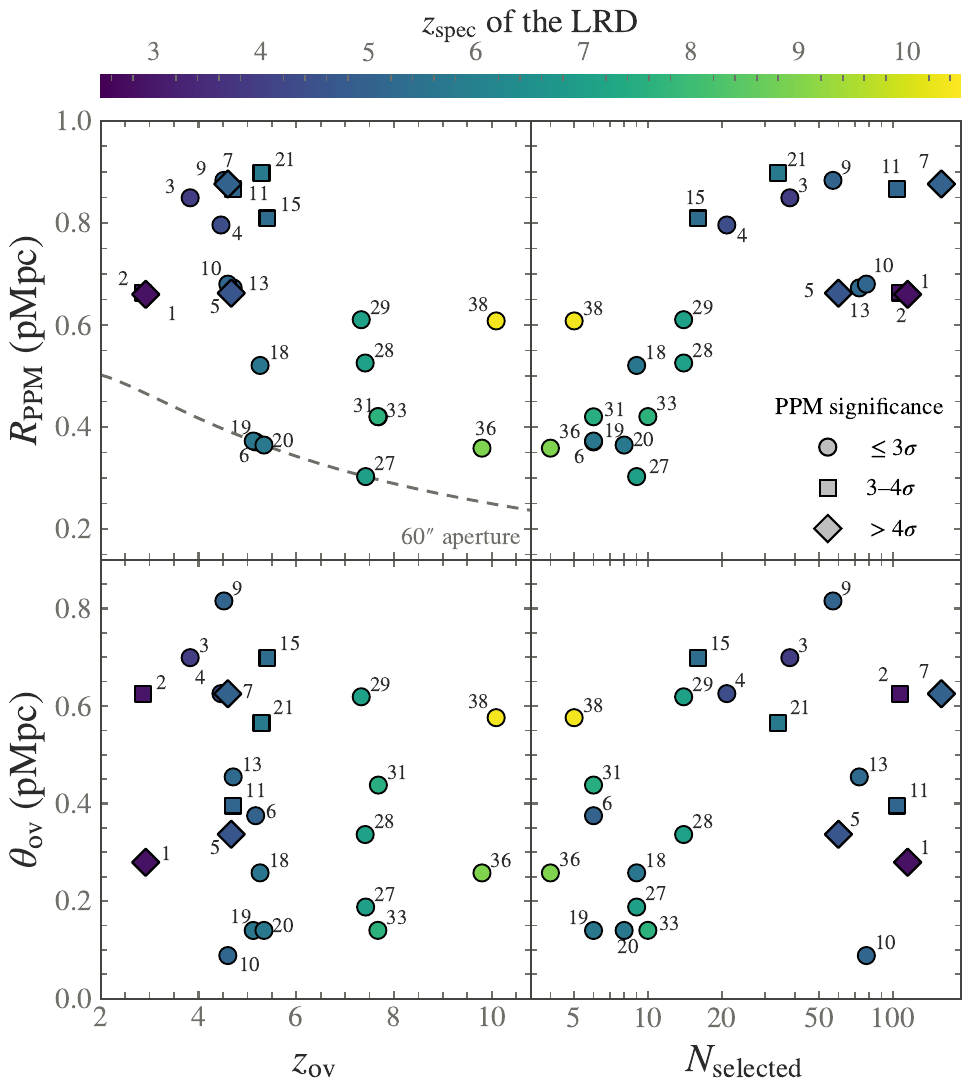}
\caption{Physical size of the PPM overdensities $R_{\rm PPM}$ (top) and projected
separation $\theta_{\rm ov}$ (bottom) between the LRD and the overdensity peak as a fuction of the redshift of the overdensity $z_{\rm ov}$ (left) and the estimated richness $N_{\rm selected}$ (right).}
\label{fig:ppm_sizes}
\end{figure}

\subsection{Structural properties of the overdensities}
\label{sec:ppm_struct}

Figure~\ref{fig:ppm_sizes} shows the physical sizes and miscentering of the PPM overdensities associated with the LRDs, as a function of their redshift and estimated richness, as further discussed in the following.

\subsubsection{Richness} The richness of the associated overdensities ranges from $N_{\rm selected}=4$ to 158. Overdensities at
$z_{\rm ov}<5$ are much richer (median $N_{\rm selected}\simeq76$) than those at higher redshift (median $N_{\rm selected}=9$). As for
other PPM studies, this is expected, since the photometric catalogue is flux-limited and the number density of selected galaxies
decreases with redshift; at the highest redshifts, the overdensities consist of a handful of galaxies, and their significance is
correspondingly lower ($\leq2.6\sigma$ at $z_{\rm ov}>7$).

Interestingly, the PPM is designed to detect overdensities around a positional prior even at low number counts, namely when only a few galaxies are selected but the expected field density in the same aperture is even lower (Table~\ref{tab:ppm_dz06}). Before this work, the PPM led to the discovery of a number of low-richness overdensities. These include the one around the radio galaxy COSMOS~FRI~03 ($N_{\rm selected}\simeq10$; \citealt{Castignani2014b}), which coincides with Peak~3 of Hyperion at $z_{\rm spec}=2.45$ \citep[see also][]{Diener2013,Diener2015,franck_candidate_2016,Cucciati2018}, and the group around the submillimetre galaxy GN10 at $z_{\rm spec}=5.3$ ($N_{\rm selected}=12$; \citealt{Calvi23}), later confirmed with JWST/NIRCam slitless spectroscopy as one the most distant  group in GOODS-N \citep{Sun2024}. The depth of the JWST imaging, well beyond the ground-based photometry used in these works, allows us to extend the search out to $z\sim10$.

\subsubsection{Size and redshift} The PPM radii of the associated overdensities range between 0.30 and 0.90\,pMpc (2.3--6.7\,cMpc), with
a median of 0.66\,pMpc (3.8\,cMpc).
The apparent decrease of the physical sizes with
redshift is mostly due to the conversion from angular to physical units. These sizes are comparable to those ($\lesssim1$~Mpc) previously found with the PPM around
SMGs  \citep{Calvi23,Deng2026} or around radio galaxies 
\citep{Castignani2014b,Castignani2019,Galois2026}. They correspond to overdense regions (e.g. cores, groups) embedded within the complex filamentary structures of  protoclusters, whose total
extent can reach 10--40\,pMpc \citep[e.g.][]{Muldrew15}.

\subsubsection{Miscentering between the LRD and the overdensity peak} The projected separations between the LRDs and the overdensity
peaks span a broad range, $\theta_{\rm ov}\simeq0.09$--0.82\,pMpc, without significant trends with either the richness
(Spearman $\rho=0.34$, $p=0.12$) or the redshift ($\rho=-0.32$, $p=0.13$). However, as found for SMGs
\citep{Calvi23}, small offsets are preferentially associated with poor overdensities: 8 of the 12 overdensities with
$N_{\rm selected}\leq20$ have $\theta_{\rm ov}<0.4$\,pMpc, while 7 of the 11 richest have $\theta_{\rm ov}\geq0.4$\,pMpc. This
suggests that, in the latter cases, either the LRD lies in the outskirts of the overdensity core, or a more overdense region is
found by the PPM in its megaparsec-scale surroundings. Altogether, the miscentering values correspond to only a small fraction of
the total extent of protoclusters, consistent with the LRDs being embedded in the large-scale overdensities, although not necessarily
at their centres.

\begin{table*}
\centering
\footnotesize
\setlength{\tabcolsep}{3pt}
\renewcommand{\arraystretch}{1.22}
\renewcommand{\arraystretch}{1.1}
\caption{PPM overdensities associated with the LRDs with $|\delta z|/(1+z_{\rm spec})<0.1$.}
\label{tab:ppm_dz06}
\begin{tabular}{lccccccccccc}
\hline\hline
Name & $z_{\rm spec}$ & (R.A.)$_{\rm ov}$ & (Dec.)$_{\rm ov}$ & $\theta_{\rm ov}$ & $z_{\rm ov}$ & $\delta z/(1+z_{\rm spec})$ & Sig. & $N_{\rm selected}$ & $\mathcal{R}_{\rm PPM}$ & $\mathcal{R}_{\rm ov}$ & $f_{\rm mask}$ \\
  &  & (J2000) & (J2000) & ($''$) &  &  & ($\sigma$) & ($N_{\rm mfd}$) & ($''$) & ($''$) &  \\
(1) & (2) & (3) & (4) & (5) & (6) & (7) & (8) & (9) & (10) & (11) & (12) \\
\hline
LRD\,1 & 2.868 & 09:59:28.1 & +02:09:44.0 & 36.0 & $2.92\pm0.08$ & $+0.013$ & 5.1 & 115 (67.3) & 85 & 52 & 0.02 \\
LRD\,2 & 2.925 & 09:59:29.8 & +02:16:18.3 & 80.1 & $2.87\pm0.08$ & $-0.015$ & 3.9 & 107 (67.4) & 85 & 54 & 0.04 \\
LRD\,3 & 3.926 & 10:00:37.6 & +02:22:08.2 & 98.8 & $3.83\pm0.08$ & $-0.018$ & 2.3 & 38 (26.5) & 120 & 103 & 0.04 \\
LRD\,4$^{\dagger}$ & 4.371 & 10:00:40.6 & +02:07:21.0 & 94.3 & $4.46\pm0.06$ & $+0.017$ & 2.0 & 21 (13.1) & 120 & 111 & 0.06 \\
LRD\,5 & 4.633 & 10:00:27.4 & +02:25:29.2 & 51.9 & $4.67\pm0.08$ & $+0.007$ & 4.1 & 60 (36.7) & 102 & 76 & 0.09 \\
LRD\,6$^{\dagger}$ & 4.970 & 10:00:29.5 & +02:13:12.6 & 60.7 & $5.17\pm0.05$ & $+0.034$ & 2.0 & 6 (2.0) & 60 & 43 & 0.04 \\
LRD\,7 & 5.024 & 10:00:32.8 & +02:26:21.1 & 95.6 & $4.60\pm0.07$ & $-0.070$ & 5.0 & 158 (102.1) & 134 & 90 & 0.04 \\
LRD\,9 & 5.052 & 09:59:34.6 & +02:33:29.0 & 123.7 & $4.52\pm0.09$ & $-0.088$ & 2.3 & 57 (41.1) & 134 & 121 & 0.04 \\
LRD\,10 & 5.120 & 10:00:16.6 & +02:27:21.1 & 13.5 & $4.60\pm0.08$ & $-0.085$ & 2.8 & 78 (55.3) & 104 & 66 & 0.13 \\
LRD\,11 & 5.126 & 09:59:58.9 & +02:29:33.9 & 61.2 & $4.71\pm0.07$ & $-0.067$ & 3.5 & 104 (71.5) & 134 & 101 & 0.04 \\
LRD\,13 & 5.205 & 10:00:36.2 & +02:22:30.3 & 70.3 & $4.71\pm0.07$ & $-0.081$ & 2.7 & 73 (50.6) & 104 & 71 & 0.11 \\
LRD\,15 & 5.317 & 09:59:29.2 & +02:29:29.9 & 115.7 & $5.41\pm0.07$ & $+0.014$ & 3.3 & 16 (5.6) & 134 & 119 & 0.02 \\
LRD\,18$^{\dagger}$ & 5.645 & 10:00:17.2 & +02:01:13.5 & 42.1 & $5.26\pm0.06$ & $-0.057$ & 2.0 & 9 (4.0) & 85 & 55 & 0.04 \\
LRD\,19$^{\dagger}$ & 5.686 & 10:00:17.4 & +02:29:33.0 & 22.5 & $5.12\pm0.06$ & $-0.084$ & 2.0 & 6 (2.2) & 60 & 35 & 0.03 \\
LRD\,20 & 5.712 & 10:01:10.4 & +02:14:52.9 & 23.0 & $5.34\pm0.09$ & $-0.055$ & 2.1 & 8 (2.9) & 60 & 35 & 0.01 \\
LRD\,21 & 5.724 & 09:59:54.6 & +02:02:34.2 & 92.6 & $5.29\pm0.09$ & $-0.065$ & 3.3 & 34 (16.4) & 147 & 97 & 0.06 \\
LRD\,27 & 6.999 & 10:00:44.7 & +02:20:19.6 & 37.2 & $7.42\pm0.08$ & $+0.054$ & 2.5 & 9 (3.5) & 60 & 32 & 0.03 \\
LRD\,28 & 7.037 & 10:00:28.5 & +02:24:24.8 & 66.6 & $7.41\pm0.06$ & $+0.046$ & 2.6 & 14 (6.6) & 104 & 78 & 0.10 \\
LRD\,29 & 7.060 & 09:59:58.2 & +02:06:08.1 & 121.7 & $7.33\pm0.08$ & $+0.035$ & 2.3 & 14 (6.4) & 120 & 103 & 0.08 \\
LRD\,31 & 7.510 & 09:59:18.4 & +02:12:51.8 & 88.6 & $7.68\pm0.08$ & $+0.020$ & 2.1 & 6 (1.8) & 85 & 78 & 0.08 \\
LRD\,33 & 7.646 & 09:59:47.5 & +02:27:21.0 & 28.3 & $7.67\pm0.07$ & $+0.003$ & 2.6 & 10 (4.1) & 85 & 65 & 0.02 \\
LRD\,36 & 8.960 & 09:59:39.2 & +02:18:24.7 & 61.1 & $9.80\pm0.09$ & $+0.084$ & 2.0 & 4 (1.1) & 85 & 56 & 0.04 \\
LRD\,38 & 10.361 & 10:00:22.2 & +02:24:58.0 & 139.3 & $10.09\pm0.01$ & $-0.024$ & 2.5 & 5 (1.2) & 147 & 134 & 0.11 \\
\hline
\end{tabular}
\tablefoot{(1) LRD identifier (Table~\ref{tab:coords}); (2) spectroscopic redshift of the LRD;
(3)--(4) coordinates of the overdensity peak; (5) angular separation between the LRD and the overdensity peak; (6) redshift of the overdensity and its uncertainty;
(7) redshift separation $\delta z/(1+z_{\rm spec})$, with $\delta z=z_{\rm ov}-z_{\rm spec}$; (8) significance of the overdensity; (9) number of selected galaxies in the overdensity ($N_{\rm selected}$) and, in parentheses, the average number of galaxies from the field ($N_{\rm mfd}$); (10)--(11) radius of the overdensity as found by the PPM and by the wavelet transform; (12) fraction of the PPM overdensity that is masked.
$^{\dagger}$ Overdensities taken from the PPM run with $\Delta z=0.220$; the rest is from the run with $\Delta z=0.295$.}
\end{table*}

\begin{table}
\centering
\fontsize{9}{12}\selectfont
\setlength{\tabcolsep}{1.2pt}
\renewcommand{\arraystretch}{1.1}
\caption{Spectroscopic systems centred on the LRDs.}
\label{tab:lrd_systems}
\begin{tabular}{@{}l@{\hspace{5pt}}ccccccc@{}}
\hline\hline
System & $z_{\rm group}$ & $N_{\rm tot}$ & $N_{\rm LRD}$ & $\delta v_{\rm link}$ & $\sigma_v$ & $R_{200}$ & $\log M_{200}$ \\
 & & & & (km\,s$^{-1}$) & (km\,s$^{-1}$) & (pMpc) & ($M_\odot$) \\
(1) & (2) & (3) & (4) & (5) & (6) & (7) & (8) \\
\hline
LRD\,1                   & 2.869 & 4 & 1 & 750  & $446\pm154$ & 0.26 & $13.32^{+0.39}_{-0.55}$ \\
LRD\,2                   & 2.928 & 4 & 1 & 750  & $258\pm72$ & 0.15 & $12.60^{+0.32}_{-0.43}$ \\
LRD\,3                   & 3.930 & 3 & 1 & 750  & $360\pm153$ & 0.15 & $12.88^{+0.46}_{-0.72}$ \\
LRD\,5                   & 4.632 & 4 & 1 & 750  & $377\pm127$ & 0.13 & $12.86^{+0.38}_{-0.54}$ \\
LRD\,6                   & 4.974 & 3 & 1 & 1500 & $682\pm263$ & 0.21 & $<13.60$ \\
LRD\,11+12           & 5.133 & 3 & 2 & 750  & $318\pm127$ & 0.09 & $12.58^{+0.44}_{-0.66}$ \\
LRD\,13                  & 5.192 & 3 & 1 & 1500 & $618\pm231$ & 0.18 & $<13.44$ \\
LRD\,17                  & 5.635 & 3 & 1 & 750  & $445\pm198$ & 0.12 & $12.97^{+0.48}_{-0.76}$ \\
LRD\,19                  & 5.697 & 3 & 1 & 1500 & $635\pm222$ & 0.17 & $<13.43$ \\
LRD\,20                  & 5.697 & 4 & 1 & 1500 & $751\pm209$ & 0.20 & $<13.65$ \\
LRD\,21                  & 5.724 & 3 & 1 & 750  & $330\pm109$ & 0.09 & $12.57^{+0.37}_{-0.52}$ \\
LRD\,22                  & 5.761 & 4 & 1 & 750  & $503\pm166$ & 0.13 & $13.12^{+0.37}_{-0.52}$ \\
LRD\,26--28              & 7.019 & 4 & 3 & 1500 & $889\pm267$ & 0.18 & $<13.75$ \\
\hline
\end{tabular}
\tablefoot{(1) LRD(s) at the centre of the system; (2) mean redshift of the system; (3) number of members within
$R<2$\,pMpc and $|\delta v|<\delta v_{\rm link}$, including the central LRD; (4) number of LRDs among the members; (5) velocity linking length; (6) line-of-sight velocity dispersion; (7)--(8) $R_{200}$ and $M_{200}$.}
\end{table}

\begin{figure}
\centering
\includegraphics[width=\columnwidth]{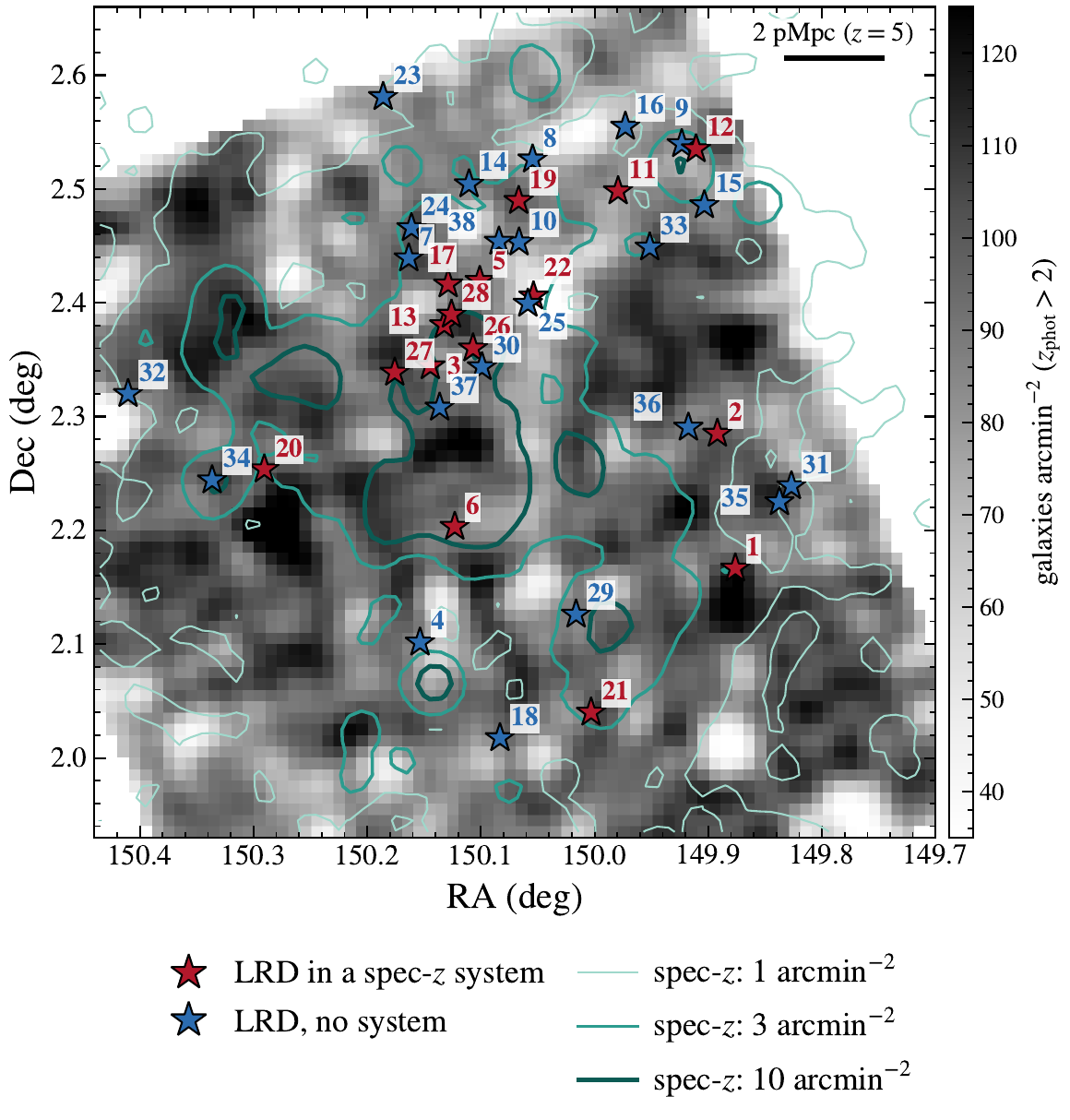}
\caption{Sky distribution of the 38 LRDs (stars) over the surface density of COSMOS-Web
galaxies (greyscale) and of spectroscopic redshifts at $z_{\rm spec}>2$ (green contours).}
\label{fig:sky_coverage}
\end{figure}

\section{Spectroscopic systems around the LRDs}
\label{sec:fof}

To independently assess the overdensities identified by the PPM, we complemented the photometric analysis with a search for spectroscopically confirmed galaxy associations around the LRDs. {For this purpose, we used the COSMOS spectroscopic compilation of \citet{Khostovan26}, already introduced in Sect.~\ref{sec:sample}. Given the sparse and highly inhomogeneous spectroscopic coverage, particularly at the highest redshifts, we adopted an LRD-centred search rather than a blind group-finding approach. This allows us to identify spectroscopic companions around each LRD, investigate whether the overdensities identified by the PPM are also traced by spectroscopically confirmed galaxies and, where possible, characterise the kinematics of their associated structures.} The methodology adopted for this spectroscopic characterization is described in Appendix~\ref{app:FoF_LRDs}.

\subsection{Results of the LRD-centred search}
\label{sec:spec_systems}

{Figure~\ref{fig:sky_coverage} shows the LRD distribution on the sky. Those associated with spectroscopic systems lie
mostly at $z<6$ and in the central part of the field, where the spectroscopic sampling is densest, whereas the
LRDs at $z>7$ fall in regions with few or no spectroscopic galaxies at their redshift.} 

Thirteen systems, containing 16 LRDs, reach $N_{\rm tot}\geq3$. Eight of them, around 9 LRDs (LRDs~1,
2, 3, 5, 11+12, 17, 21 and 22), are identified with $\delta v_{\rm link}=750$\,km\,s$^{-1}$. Their velocity dispersions range from
$\sigma_v\simeq260$ to 500\,km\,s$^{-1}$, and their masses from $\log(M_{200}/M_\odot)\simeq12.6$ to 13.3, with a median of 12.9, typical of
galaxy groups. The other five systems (around LRDs~6, 13, 19, 20 and 26+27+28) reach $N_{\rm tot}\geq3$ only when the velocity window
is expanded to $\delta v_{\rm link}=1500$\,km\,s$^{-1}$, owing to members at $750<|\delta v|<1500$\,km\,s$^{-1}$. Their velocity dispersions
($\sigma_v\simeq620$--890\,km\,s$^{-1}$) approach the value expected for unrelated galaxies uniformly distributed in velocity
($1500/\sqrt{3}\simeq870$\,km\,s$^{-1}$), and are likely inflated by interlopers. We therefore regard their masses, computed in the
enlarged window, as upper limits ($\log(M_{200}/M_\odot)<13.4$--13.8).

Two systems contain more than one LRD: LRDs~11 and 12 at $z_{\rm group}=5.133$, and LRDs~26, 27 and 28 at $z_{\rm group}=7.019$. Given the
low number density of LRDs, finding two or three of them within the same cylinder is noteworthy. In addition, the system of LRD\,5,
at $z_{\rm group}=4.632$, lies within a known association of SMGs at $z=4.62$ \citep{Mitsuhashi21}, which also
overlaps in projection with the PPM overdensities of several LRDs at $z_{\rm spec}\simeq5.1$. We discuss these structures in more
detail in Sect.~\ref{sec:high-z}. The properties of the spectroscopic systems, including their membership and dynamical estimates are summarised in Table~\ref{tab:lrd_systems}.

Seven LRDs have a single spectroscopic companion within 2\,pMpc, namely LRDs~8, 10, 15 and 18, within
750\,km\,s$^{-1}$, and LRDs~4, 24 and 30, within 1500\,km\,s$^{-1}$. Their projected separations of 0.8--1.8\,pMpc
suggest relatively wide associations rather than close pairs. For the remaining 15 LRDs, no companion is detected
within 2\,pMpc and $|\delta v|<1500$\,km\,s$^{-1}$. However, the highly non-uniform spectroscopic coverage
(Fig.~\ref{fig:sky_coverage}), where only a few tens of galaxies at $z>7$ are available across COSMOS-Web, prevents us from interpreting these non-detections as evidence of isolation. 

\subsection{Robustness of the dynamical masses}
\label{sec:spec_robust}

To assess whether our results depend on the adopted linking lengths, which were fixed on physical grounds
(Appendix~\ref{app:FoF_LRDs}), we repeated the search varying them. The masses are stable around the adopted velocity
threshold: increasing it from 750 to 1000\,km\,s$^{-1}$ leaves both the membership and $M_{200}$ unchanged for six of
the eight systems, and increases the masses of the systems around LRDs~17 and 21 by 0.26 and 0.66\,dex, respectively,
which remain within the group-mass regime. Further widening the velocity window to 1500 and 3000\,km\,s$^{-1}$ adds
members to most systems and increases the masses systematically, by up to $\simeq1.7$ and $\simeq2.2$\,dex, as
expected if the additional members are unrelated galaxies along the line of sight rather than genuine members, since
the velocity window then exceeds the dispersion expected for group- and cluster-scale haloes at these redshifts.
Conversely, reducing the projected radius to 1\,pMpc leaves each LRD with at most one spectroscopic companion, so
that $R_{\rm link}=2$\,pMpc is the smallest radius that allows a dynamical mass estimate with the current
spectroscopic sampling. The adopted linking lengths therefore represent the most conservative choice that yields
measurable systems, and the conclusion that the LRDs reside in group-scale haloes does not depend on the exact
velocity threshold.

\begin{figure*}
\centering
\includegraphics[width=0.9\linewidth]{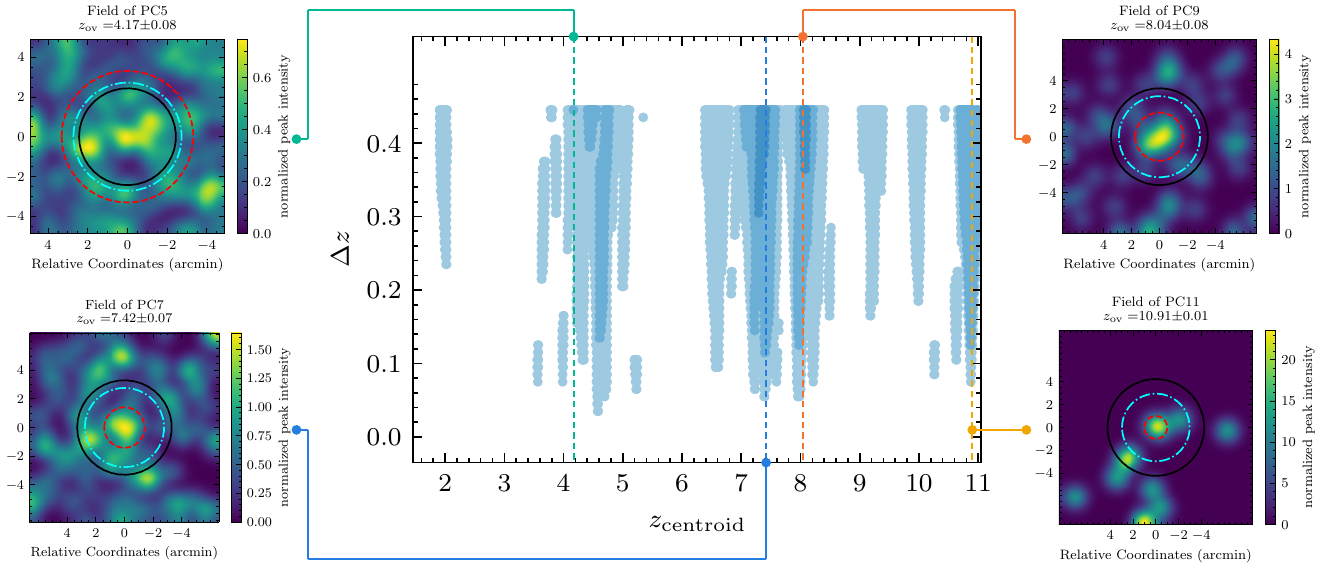}
    \caption{PPM plot centred around PC11, where darker colours indicate more significant detections, starting from $2\sigma$ in steps of $1\sigma$. 
   Density maps of  protocluster candidates (PC~5, 7, 9, and 11) are shown to the left and right sides of the PPM plot. 
    The solid black and dashed red circles are centred at the projected space coordinates of the overdensity. The former has a radius of 1 pMpc, estimated at $z_{\rm ov}$, while the latter, with a radius $\mathcal{R}_{\rm PPM}$, denote the region within which the PPM detects the overdensity. The
    dotted-dashed cyan circle is centred at the peak of the detection as found by the wavelet transform and has a radius $\mathcal{R}_{\rm ov}$.}
    \label{fig:zoom_PPM_PC11}
\end{figure*}

\section{Serendipitous overdensity detections}
\label{sec:serendipitous_overdensities}

In the previous sections, we identified and characterised the overdensities associated with the LRDs in our sample. Since the PPM can efficiently probe the line of sight of given targets over a wide redshift range, we also looked for high-significance overdensities at any redshift in the direction of each LRD.

We first considered all the overdensities found by the PPM with fixed redshift bin $\Delta z=0.295$ at
$z_{\rm ov}>2$, centred on the LRDs. Since the PPM apertures of nearby LRDs overlap, the same structure can be detected along
different lines of sight.  We therefore merged the detections with $|z_{\rm ov}-z_{\rm spec}|<0.15$ and separation $<2.5'$, and kept the
most significant one, leaving 207 unique overdensities. To perform the merging, we adopted the projected space coordinates of the overdensity (R.A$_{\rm ov}$, Dec.$_{\rm ov}$), as found using the wavelet transform (see Sect.~\ref{sec:ppm}). The peak of the overdensity found by the wavelet transform is generally offset from the LRD (median $\theta_{\rm ov}=0.44$\,pMpc). We then removed those overdensities associated with the LRDs as they are already in our sample and selected those with significance $\geq3\sigma$ and above the 90th percentile of the significance distribution, at fixed redshift ($z_{\rm ov}$). This gives 20 candidates.

In order to robustly identify the overdensity peaks, we ran the PPM again, centred at the coordinates (R.A$_{\rm ov}$, Dec.$_{\rm ov}$), as found by the wavelet tranform. The new peaks, as found by the wavelet characterization lie close to the original ones, with a median shift of 0.06\,pMpc, about 14\% of the
original offset from the LRDs, showing that the centres are stable. For five structures whose new peak was still shifted or poorly defined in the density maps, we ran the PPM a third time, centred
on the new position.

We considered as robust the
structures that, after re-centring, have significance $\geq3\sigma$ and above the 90th percentile of the significance distribution.  We are left with 11 protocluster candidates, which we name PC1 to PC11 in order of increasing redshift (Table~\ref{tab:ppm_serendipitous}).
They span $2.5\leq z_{\rm ov}\leq10.9$, with significances from $3.2\sigma$ to $7.4\sigma$, PPM radii of 0.24--1.36\,pMpc.  
PC8 lies $\sim30''$ (0.15 pMpc) from the edge of the COSMOS-Web footprint with a masked fraction of 34\%; its significance may therefore be affected by edge effects. For all other protocluster candidates, the masked fraction is $\leq7\%$, hence negligible.

The morphology of the detected overdensities is etherogenous. Some overdensities appear compact, compatible with being rich groups at high redshifts often embedded in a complex surrounding filamentary structure, while other overdensities are more extended and diffuse. Examples of such complex overdensities are provided in the PPM plot displayed in Fig.~\ref{fig:zoom_PPM_PC11}, centred around PC11 ($z_{\rm ov}=10.91$). Interestingly, a number of high-$z$ significant overdensities are detected along its line of sight: PC5 ($z_{\rm ov}=4.17$), PC7 ($z_{\rm ov}=7.42$), and  PC9 ($z_{\rm ov}=8.04$), all highlighted in the figure, together with their associated density maps.

\begin{table*}
\centering
\fontsize{9}{10}\selectfont
\setlength{\tabcolsep}{3pt}
\renewcommand{\arraystretch}{1.1}
\caption{Serendipitous PPM overdensities at $z_{\rm ov}>2$ detected along the line of sight of the LRDs, after re-centring the PPM on the overdensity peaks.}
\label{tab:ppm_serendipitous}
\begin{tabular}{lcccccccclcl}
\hline\hline
Name & (R.A.)$_{\rm ov}$ & (Dec.)$_{\rm ov}$ & $z_{\rm ov}$ & Sig. & Level & $N_{\rm selected}$ & $\mathcal{R}_{\rm PPM}$ & $\mathcal{R}_{\rm ov}$ & Ref. LRD & $\theta_{\rm ov}$ & Other LRDs \\
 & (J2000) & (J2000) & & ($\sigma$) & (perc.) & ($N_{\rm mfd}$) & ($''$ [pMpc]) & ($''$ [pMpc]) & & ($''$ [pMpc]) & \\
(1) & (2) & (3) & (4) & (5) & (6) & (7) & (8) & (9) & (10) & (11) & (12) \\
\hline
PC1 & 10:01:21.2 & +02:14:34.5 & $2.52\pm0.08$ & 6.3 & 95 & 342 (228.7) & 159 [1.28] & 109 [0.87] & LRD\,20 & 176 [1.42] & 34 \\
PC2 & 10:00:22.0 & +02:24:45.1 & $3.17\pm0.08$ & 4.1 & 90 & 48 (23.1) & 60 [0.45] & 36 [0.28] & LRD\,5 & 41 [0.31] & 17 \\
PC3 & 09:59:30.8 & +02:08:45.3 & $3.25\pm0.09$ & 5.5 & 95 & 141 (83.6) & 120 [0.90] & 72 [0.54] & LRD\,1 & 75 [0.57] & -- \\
PC4 & 10:00:28.0 & +02:23:03.7 & $3.65\pm0.07$ & 4.7 & 95 & 40 (15.9) & 60 [0.43] & 36 [0.26] & LRD\,26 & 94 [0.68] & 3, 13, 28 \\
PC5 & 10:00:36.2 & +02:25:35.6 & $4.17\pm0.08$ & 4.2 & 90 & 243 (162.6) & 199 [1.36] & 137 [0.93] & LRD\,7 & 64 [0.44] & 5, 17 \\
PC6 & 09:59:23.5 & +02:14:44.2 & $7.38\pm0.07$ & 4.9 & 99 & 35 (14.1) & 120 [0.61] & 70 [0.36] & LRD\,35 & 83 [0.42] & 2 \\
PC7 & 10:00:35.3 & +02:28:21.7 & $7.42\pm0.07$ & 3.4 & 90 & 18 (7.1) & 85 [0.43] & 47 [0.24] & LRD\,24 & 55 [0.28] & 7, 14 \\
PC8 & 09:59:31.9 & +02:33:21.4 & $7.46\pm0.04$ & 7.4 & 99 & 25 (4.5) & 72 [0.36] & 28 [0.14] & LRD\,12 & 125 [0.63] & 9, 15 \\
PC9 & 10:00:37.8 & +02:28:23.0 & $8.04\pm0.08$ & 4.3 & 99 & 13 (2.8) & 104 [0.50] & 61 [0.30] & LRD\,24 & 29 [0.14] & 7 \\
PC10 & 09:59:30.9 & +02:17:22.0 & $10.63\pm0.09$ & 3.6 & 99 & 3 (0.1) & 60 [0.24] & 47 [0.19] & LRD\,2 & 50 [0.20] & -- \\
PC11 & 10:00:35.5 & +02:28:44.7 & $10.90\pm0.01$ & 3.2 & 99 & 2 (0.0) & 60 [0.24] & 18 [0.07] & LRD\,24 & 68 [0.26] & -- \\
\hline
\end{tabular}
\tablefoot{(1) Name of the protocluster candidate, in order of increasing redshift; (2)--(3) coordinates of the overdensity centre; (4) redshift and uncertainty; (5) significance of the overdensity; (6)
percentile associated with the overdensity, given the significance distribution at fixed redshift;  (7) number of selected galaxies in the overdensity ($N_{\rm selected}$) and, in parentheses,
the number of members after background subtraction ($N_{\rm mfd}$); (8)--(9) radius of the overdensity as found by the PPM and by the wavelet transform; (10)
LRD along whose line of sight the structure is first detected; (11) angular separation between the reference LRD and the overdensity centre; (12) other LRDs along whose line of sight the same structure is detected in the first PPM run. Angular sizes are converted into proper distances at $z_{\rm ov}$.}
\end{table*}

\section{Comparison with known structures in COSMOS}
\label{sec:literature_structures}

As an independent check of our environmental measurements, we cross-matched the LRD sample with the overdensities reported in COSMOS at $z \geq 2$. Up to $z = 3.7$ we used the 509 AMICO groups and protocluster cores of \citet{toni_cosmos-web_2025} and the literature compilation presented there (their Table~1), in which all individual overdensity peaks are listed \citep[e.g.][]{Cucciati2018, forrest_elentarimassive_2023}, adding structures published since \citep[e.g.][]{Newman2025, Deng2026}. At $z > 3.7$ we compiled protoclusters and peaks from the literature, such as Taralay and AzTEC3 at $z \sim 4.5$--5.3 \citep{Capak2011, Staab2024, Rubet2025}, and photometric candidates at $z \sim 6$--10 \citep{Higuchi2019, Brinch2023, Wu2025}. Most candidates at $z > 4$ are photometric and narrow-band-selected.

We associate an LRD with a structure if $|\delta z| \leq \sigma_{z,\rm str} + \delta z_{\rm LOS}$, where $\sigma_{z,\rm str}$ is the redshift uncertainty of the structure (zero for spectroscopic ones) and $\delta z_{\rm LOS}$ is the redshift difference corresponding to a line-of-sight separation of 3\,pMpc. Based on the projected physical separation $R$, we classify an associated LRD as \emph{central} ($R \leq 1$\,pMpc) or \emph{peripheral} ($1 < R \leq 3$\,pMpc), and as \emph{not associated} otherwise.

\begin{table}
\caption{LRDs associated with known structures in COSMOS.}
\label{tab:lrd_structures}
\centering
\small
\begin{tabular}{lllccc}
\hline\hline
Name & Class & Best match & Ref. & $\delta z$ & $R$ \\
\hline
LRD 1  & central                & AMICO\,127,    & (1)     & $-0.01$ & 0.3 \\
       &                     & PPM-PC~38/40   & (2)      & $-0.03$ & 0.3 \\
LRD 2  & central                & AMICO\,1186    & (1)      & $-0.02$ & 0.4 \\
LRD 4  & periph.$^{\dagger}$ & C\_MP55 (peak 2) & (3)    & $+0.04$ & 1.8 \\
LRD 5  & periph.$^{\dagger}$ & C\_SP15$^{a}$  & (3)      & $+0.03$ & 2.4 \\
LRD 6  & periph.$^{\dagger}$ & C\_SP35        & (3)      & $-0.01$ & 2.4 \\
LRD 8  & periph.$^{\dagger}$ & C\_SP10        & (3)      & $+0.08$ & 1.4 \\
LRD 9  & periph.$^{\dagger}$ & AzTEC4$^{b}$   & (4)      & $+0.12$ & 1.1 \\
LRD 11 & periph.$^{\dagger}$ & AzTEC4$^{b}$   & (4)      & $+0.20$ & 2.2 \\
LRD 12 & central $^{\dagger}$    & AzTEC4$^{b}$   & (4)      & $+0.21$ & 0.8 \\
LRD 15 & central $^{\dagger}$    & AzTEC4$^{b,c}$ & (4)      & $+0.39$ & 0.7 \\
LRD 16 & periph.$^{\dagger}$ & AzTEC4$^{b}$   & (4)      & $+0.42$ & 2.2 \\
LRD 17 & periph.$^{\dagger}$ & OOI-z57-005    & (5)      & $-0.06$ & 2.3 \\
LRD 20 & periph.$^{\dagger}$ & OOI-z57-005    & (5)      & $+0.01$ & 2.9 \\
LRD 26 & periph.$^{\dagger}$ & PCz7.17-04     & (6)      & $-0.25$ & 2.2 \\
LRD 27 & periph.$^{\dagger}$ & PCz7.17-04     & (6)      & $-0.25$ & 1.5 \\
LRD 28 & periph.$^{\dagger}$ & PCz7.17-04     & (6)      & $-0.21$ & 1.7 \\
LRD 29 & periph.$^{\dagger}$ & PCz6.92-04     & (6)      & $+0.17$ & 2.4 \\
LRD 30 & periph.$^{\dagger}$ & PCz7.17-04     & (6)      & $-0.11$ & 2.4 \\
LRD 36 & periph.$^{\dagger}$ & PC-3           & (7)      & $-0.24$ & 1.9 \\
LRD 37 & periph.             & PC-3           & (7)      & $+0.09$ & 2.3 \\
\hline
\end{tabular}
\tablefoot{
Only associated LRDs are shown. $R$ is the projected physical separation from the nearest structure in pMpc and $\delta z = z_{\rm LRD} - z_{\rm structure}$. None of the best-match structures are spectroscopically confirmed. $^{\dagger}$LRD association with a low-significance detection (AzTEC4, OOI-z57-005, and C3VO candidates at $z > 4$, with completeness $\lesssim$20-30\%; \citealt{hung_discovering_2025}), or the match relies on $|\delta z| > 0.1$, allowed by the large redshift uncertainty of the structure.
\tablefoottext{a}{Located in the outskirts of the spectroscopically confirmed Taralay \citep{Staab2024}.}
\tablefoottext{b}{Overdensity around an SMG with a photometric redshift \citep{Smolcic2017}.}
\tablefoottext{c}{Also lies 4.6\,pMpc from the spectroscopically confirmed AzTEC3 protocluster \citep{Capak2011}.}
\\
\textbf{References.} (1) \citet{toni_cosmos-web_2025}; (2) \citet{Deng2026}; (3) \citet{hung_discovering_2025}; (4) \citet{Smolcic2017}; (5) \citet{franck_candidate_2016}; (6) \citet{Brinch2023}; (7) \citet{Wu2025}.
}
\end{table}

\begin{figure}
\centering
\includegraphics[width=\linewidth]{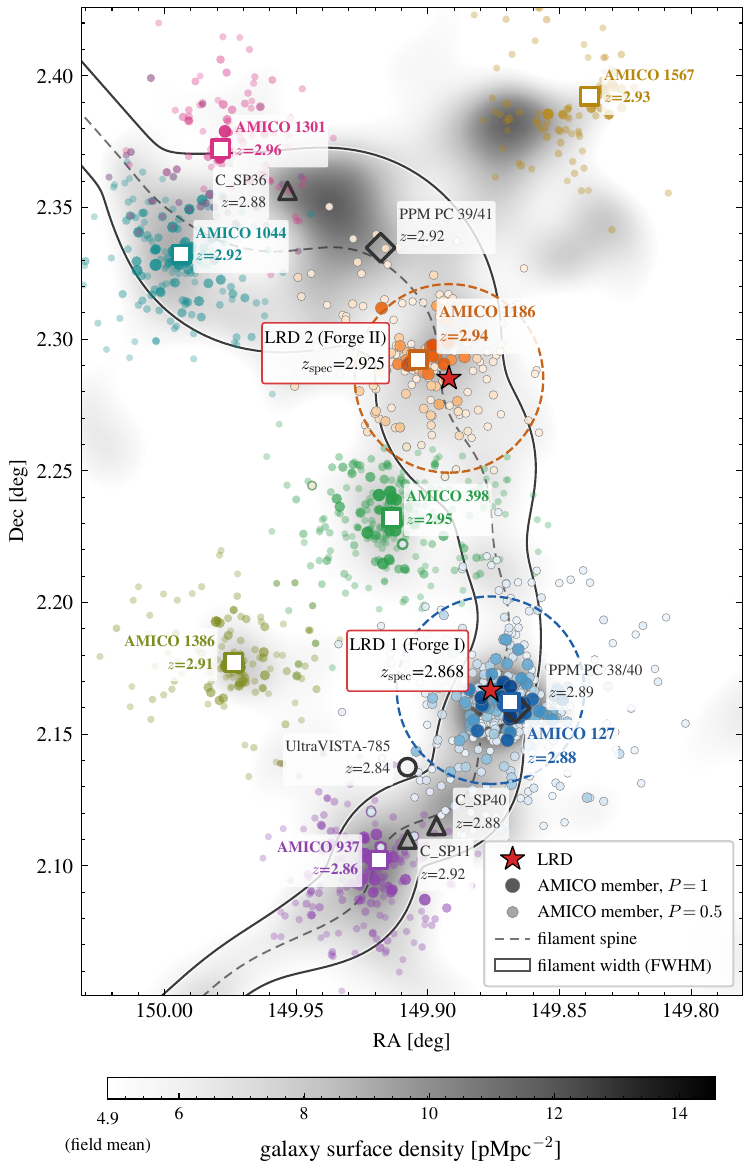}
\caption{Environment of LRD 1 (Forge I, $z=2.868$) and LRD 2 (Forge II, $z=2.925$), in the AMICO groups 127 (blue) and 1186 (orange) of \citet{toni_cosmos-web_2025}. White squares mark AMICO group centres; filled circles show their members ($P \geq 0.05$), colour-coded and sized by $P$. Open black symbols mark other structures within the redshift window adopted for the matching of either LRD: PPM \citep[diamonds;][]{Deng2026}, C3VO \citep[triangles;][]{hung_discovering_2025} and photometric groups \citep[circles;][]{sarron_detectifz_2021}. Dashed circles have a radius of 1\,pMpc. The background shows the surface density of galaxies with $F150W\,<27.3$~AB, weighted by their photo-$z$ probability and smoothed with a 0.3\,pMpc Gaussian, from the field mean (white) to $\sim3\times$ that value (black). Grey dashed line and solid contour: filament spine and width (Sect.~\ref{sec:literature_structures}).}
\label{fig:amico_lrds}
\end{figure}

Only four of the 38 LRDs lie in the central region of a known structure, while 16 are peripheral and 18 are not associated with any known overdensity (Table~\ref{tab:lrd_structures}). Two of the central associations (LRD 12 and 15) rely only on the AzTEC4 overdensity, whose photometric redshift \citep{Smolcic2017} allows offsets of $\sim 0.2$--0.4, and we therefore flag it as a tentative association. All peripheral associations involve photometric candidates, most of them tentative (e.g. C3VO candidates at $z > 4$, reach completeness and purity $\lesssim$20--30\%; \citealt{hung_discovering_2025}). Spectroscopically confirmed protoclusters lie just beyond 3\,pMpc from LRD 5 (Taralay; \citealt{Staab2024}), LRD 15 (AzTEC3; \citealt{Capak2011}) and LRD 24 \citep{Brinch2024}.

The only robust central associations are for LRD 1 and LRD 2 (Forge I and II; \citealt{Fu26}) at $z \simeq 2.9$, associated to the AMICO groups 127 and 1186, respectively (Fig.~\ref{fig:amico_lrds}). Both groups are photometric detections with two spectroscopic members each; AMICO 127 is also independently recovered by \citet{Deng2026} as PPM-PC~38/40. Neither LRD is an AMICO member, as their photometric redshifts are often offset from the spectroscopic ones (see e.g. Sect.\,\ref{sec:mstar}), so the group detections are independent of the LRDs. The two LRDs are only 3.3\,pMpc apart in projection, but their velocity difference ($\delta v \approx 4400$\,km\,s$^{-1}$) suggests two distinct groups rather than a single bound system. However, as shown in Fig.~\ref{fig:amico_lrds}, we found they are embedded in a larger structure: a chain of AMICO groups/cores at $2.86 \lesssim z \lesssim 2.96$, together with C3VO and PPM candidates, traces a ridge in the photo-$z$-weighted galaxy density on which Forge I sits at the strongest peak ($\sim$2.6 times the field mean). We traced this ridge by connecting the region of the density map above the field mean that contains the two LRDs and highlighting its longest branch which defines the filament spine; the local width is the full width at half maximum (FWHM) of the density profile perpendicular to the spine. The resulting filament extends over $\sim$13\,pMpc in projection, with a median width of $\sim$1.0\,pMpc and a median density along the spine of 1.6 times the field mean. Both LRDs lie within 0.1\,pMpc of the spine, together with the AMICO groups 937, 127, 1186 and 1044 ($\lesssim$0.3\,pMpc), while AMICO 398 and 1301 lie just outside the filament width ($\sim$0.9--1.1\,pMpc). In comoving units, the projected length corresponds to $\sim$50\,cMpc, which, considering also the truncation by the field edge, places the structure among the longest filaments found in simulations and by filament finders such as {\sc DisPerSE} \citep[$L \geq 20$\,cMpc;][]{Sousbie2011,GalarragaEspinosa2020,Wallace2026}. The measured half width (corresponding to $\sim$1.4--2\,cMpc) is consistent with the median filament radius of $\sim$2--2.5\,cMpc predicted at $z \sim 3$--4 in simulations, which decreases to $\sim$1\,cMpc at $z \lesssim 1$ \citep{Wang2024}.

The configuration found for this structure resembles the multi-peak Hyperion proto-supercluster at $z \simeq 2.45$ in the same field \citep{Cucciati2018}, while the VUDS protocluster at $z = 2.895$ \citep{Cucciati2014} lies only $\sim$8\,pMpc south-east of Forge I, in the direction in which the filament continues, at a redshift between those of the two LRDs. To our knowledge, the structure we characterise here has not been reported before. Since it is identified mostly from photometric redshifts and extends over a redshift range of $\approx 0.1$, spectroscopic follow-up is needed to confirm that the groups form a coherent filament and whether it connects to the VUDS protocluster. If confirmed, the two Forge sources, both caught in transition towards typical quasars \citep{Fu26}, would trace the outskirts of a large structure in assembly, namely group-scale cores along a filament rather than the core of a massive protocluster.

Overall, this comparison with the literature shows that most LRDs lie in the periphery of known overdensities or within groups embedded in a filament. This is consistent with the picture emerging from our LRD environmental characterisation, which we discuss below.

\section{Discussion}
\label{sec:discussion}
We characterised the megaparsec-scale environments of 38 spectroscopically confirmed LRDs at $z\simeq2.9-10.4$. In the following, we combine the results of the PPM and of the LRD-centred spectroscopic search to discuss the environments of the
LRDs, their location within the large-scale structure, and their link with the growth of black holes.

\subsection{LRDs preferentially live in groups embedded in filaments and protocluster
outskirts}
\label{sec:disc_overdense}

The PPM associates $\geq2\sigma$ megaparsec-scale overdensities for  23 of the 38 LRDs ($61^{+7}_{-8}$\%). Most (16) of these overdensities are,
however, of modest  $\sim2-3\sigma$ significance, while seven LRDs ($18^{+8}_{-5}$\% of the sample) are associated with overdensities at
$\geq3\sigma$, and three ($8^{+7}_{-2}$\%) at $\geq4\sigma$. The fraction of LRDs in overdense regions is comparable to that of SMGs in COSMOS \citep[$\simeq61\%$,][]{Deng2026} but lower than that
found with the same method for SMGs in GOODS-N \citep[$\simeq92\%$,][]{Calvi23} as well as radio galaxies \citep[$\simeq69\%$,][]{Castignani2014b}. For the latter class, similar fractions have been independently found using {\it Spitzer} colours to indentify the overdensities \citep[$\simeq55-73\%$,][]{Galametz2012,Wylezalek2013}.

Interestingly, radio galaxies such as MRC~0316$-$257 or the Spiderweb galaxy
\citep{Kuiper2012, Hatch2014} are often associated with the progenitors of
brightest cluster galaxies (BCGs), while a number of SMGs have been found in protocluster cores, such as SPT2349$-$56
\citep{Miller18}. At least a substantial fraction of these
galaxies is thus expected to form at the nodes of the cosmic web, where
protocluster cores are assembling. As discussed further below, our results
suggest that LRDs are instead preferentially hosted in less
overdense regions (e.g.\ groups) embedded within the filamentary structures of
the cosmic web.
A coherent picture emerges from the comparison with previously identified structures 
in COSMOS (Sect.~\ref{sec:literature_structures}).
Most LRDs are indeed associated with the central region of groups embedded in a filament (e.g. Forge~I and II) or  are located in the outskirts of known protoclusters.

The PPM and the wavelet-based analyses suggest complex megaparsec-scale environments surrounding the LRDs (e.g. compact groups, filamentary structures, or extended overdensities). 
PPM radii ($\simeq0.3$--0.9\,pMpc) for the LRD overdensities are a few times larger than the 
$R_{200}$ of the spectroscopically identified systems 
(0.09--0.26\,pMpc), see Table~\ref{tab:lrd_systems}. The PPM thus probes the environment on 
scales extending beyond the individual haloes hosting the LRDs, 
potentially encompassing their infall regions and the surrounding 
large-scale structure. 
Furthermore, the LRDs 
are offset from the overdensity peaks by 
$\theta_{\rm ov}\simeq0.09$--0.82\,pMpc 
(Sect.~\ref{sec:ppm_struct}).
Similar spatial offsets have been reported 
for SMGs, which are typically located 
0.4--1\,pMpc from the centres of their associated overdensities 
\citep{Calvi23}.

Despite hosting overmassive black holes, LRDs are characterised 
by relatively modest stellar masses (median 
$\log(M_\star/M_\odot)\simeq9.8$; Sect.~\ref{sec:disc_bh}). Their location within the cosmic web may provide favourable 
conditions for rapid black hole growth, as cold gas can be 
efficiently supplied along the filaments feeding the assembling 
protocluster cores (Sect.~\ref{sec:disc_accretion}). 
In this respect, LRDs may trace the large-scale filamentary 
structure of protoclusters, similarly to other populations of 
high-redshift galaxies, such as Ly$\alpha$ emitters and 
Lyman-break galaxies \citep[see e.g. SSA22 protocluster at $z=3.1$;][]{Umehata2019}.
This interpretation is consistent with recent studies reporting 
LRDs in modest overdensities or compact galaxy groups 
\citep{matthee2025,Merida2026}, as well as with the finding that 
their environments become comparable to those of typical 
galaxies at $z\sim3.5$ \citep{zhang2026}.

The spectroscopic characterisation of the LRDs' environments yields consistent results. Thirteen systems, containing 16 LRDs, are groups with $\log(M_{200}/M_\odot)\simeq13$ and $N_{\rm tot}\geq3$ spectroscopic members (Table~\ref{tab:lrd_systems}). These halo masses are comparable to those of UV-luminous quasars at $z\sim6$ \citep{eilers2024,pizzati2024}, but one order of magnitude above those inferred from the clustering of broad-line AGN at $z\sim5$--6 \citep{arita2025,lin2026}. Our systems are, however, biased towards the regions with the best spectroscopic coverage, so that we cannot exclude that the remaining LRDs may live in
lower-mass haloes. 

Altogether, our results suggest that LRDs typically live in groups along the
filaments of the cosmic web.
This picture helps to reconcile the apparently discrepant results in the literature. LRDs have been found in isolated or
underdense regions \citep{carranzaescudero2025,zhang2026}, in modest groups \citep{matthee2025,Merida2026}, and, in a few cases,
in rich structures \citep{labbe2024,schindler2025,chapman2026}.

\begin{figure}
\centering
\includegraphics[width=\linewidth]{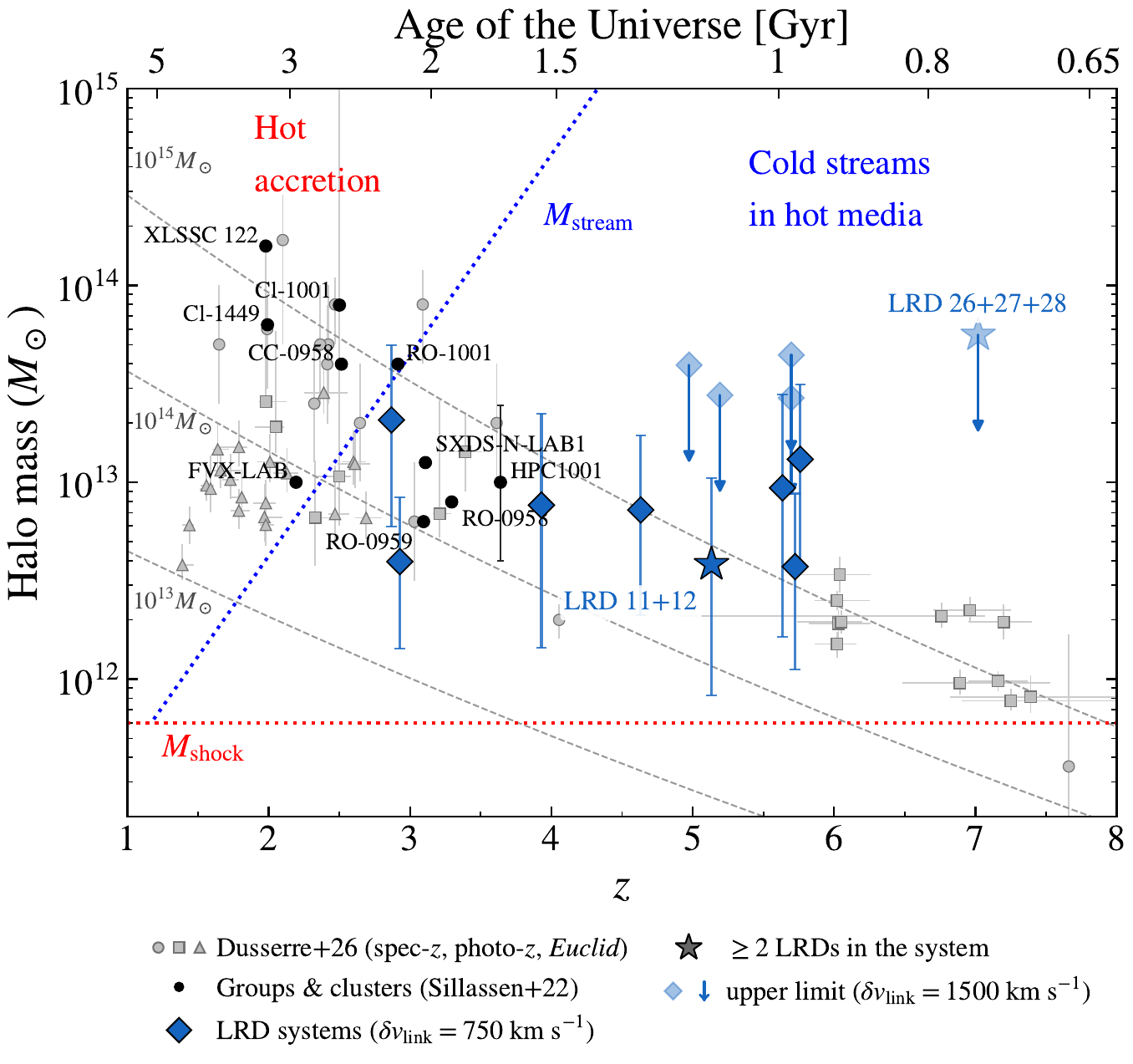}
\caption{Halo mass as a function of redshift. Blue diamonds and stars show the dynamical masses of the
spectroscopic systems around the LRDs.
Structures from the literature are also shown for comparison. They are taken from \citet{Dusserre2026}, \citet{Sillassen22}, and references therein. See caption for details.
Dashed grey lines show the average mass growth of haloes with $10^{13}$, $10^{14}$ and
$10^{15}\,M_\odot$ at $z=0$ \citep{Fakhouri2010}. The red and blue dotted lines show the shock-heating mass,
$M_{\rm shock}$, and the upper limit for cold streams in hot haloes, $M_{\rm stream}$, from
\citet{Dekel06}.}
\label{fig:mhalo_z}
\end{figure}

\subsection{Cold accretion, environment, and star formation of LRDs}
\label{sec:disc_accretion}

Figure~\ref{fig:mhalo_z} places the LRD systems in the halo mass--redshift plane, together with the accretion regimes of
\citet{Dekel06}. All the systems lie above the shock-heating mass, $M_{\rm shock}\simeq6\times10^{11}\,M_\odot$, so that
their haloes are massive enough to develop a hot atmosphere. At the same time, all of them fall in the regime in which cold streams of gas along the filaments of the cosmic
web penetrate the hot haloes and feed the central galaxies. The LRD hosts are therefore expected to receive large amounts of
cold gas, which can sustain both intense star formation and the rapid growth of their black holes. The halo growth tracks of \citet{Fakhouri2010} indicate that the systems at $z\lesssim5$ will grow into groups or clusters of $\sim10^{13.7}$--$10^{15}\,M_\odot$ by $z=0$, whereas those at $z\gtrsim5.5$ lie above the track of a $10^{15}\,M_\odot$ cluster,
which suggests that their dynamical masses are overestimated, as expected for poorly sampled systems that are not yet virialised.

The filamentary environments found around the LRDs in our sample (e.g. LRDs~1
and 2; Sect.\,\ref{sec:literature_structures}), and the groups hosting most of our LRDs, may ultimately regulate gas accretion of gas onto the LRDs via environmental processes such as mergers, galaxy interactions (around some of our LRDs, evidence of disturbed morphology and sign of interactions with nearby companions are indeed visible, see Appendix~\ref{app:morphology}), infall or streams of cold gas feeding star formation and SMBH accretion, as further discussed in the following.

This interpretation fits naturally with recent models of LRD formation. \citet{Dekel2026} proposed that LRDs form through wet
compaction, that is the rapid inflow of cold gas with low angular momentum towards the centre of the galaxy, after an
efficient, feedback-free phase of star formation. In this scenario, the compact, gas-rich core forms stars at a high rate,
largely obscured by dust, and feeds the central black hole. Similarly, LRDs have been proposed to form in haloes with
low spin, where the gas can collapse into a compact core \citep{Loeb2024,PacucciLoeb2025}, and in major mergers, which remove
angular momentum from the gas \citep{Urrutia26}. All these scenarios require large amounts of cold gas reaching the centre
of the galaxy, which is what the cold streams in these haloes can provide. 

The Ly$\alpha$ emission detected in some of our LRDs supports this picture\footnote{Ly$\alpha$ is detected only in a few LRDs because ground-based spectroscopy covers it only at $z\lesssim7$,
most JWST spectra do not cover it or cover it only at the low resolution of PRISM, and it is absorbed by the neutral
intergalactic medium at $z\gtrsim6$ and by dust. Its absence in the other LRDs therefore does not imply that they lack
star formation.}. Four LRDs (LRDs~4, 18, 20, and 21, at
$4.4<z<5.7$) have redshifts from Ly$\alpha$ in ground-based DEIMOS spectroscopy \citep{hasinger_deimos_2018,Mallery2012,Henry2012}, and they are all associated with overdensities (see Table~\ref{tab:ppm_dz06}). Their
Ly$\alpha$ lines are narrow (FWHM\,$\lesssim400$\,km\,s$^{-1}$), namely 5--10 times narrower than the broad Balmer lines
of LRDs, and those of LRDs~4, 18, and 20 show the red asymmetry typical of star-forming galaxies \citep{Mallery2012}.
Ly$\alpha$ is therefore likely produced on galaxy scales rather than in the broad-line region of the AGN 
\citep[e.g.][]{Ji2026}. The Ly$\alpha$ luminosities, $L_{\rm Ly\alpha}\simeq3\times10^{42}$--$10^{44}$\,erg\,s$^{-1}$, correspond to star formation rates of $\sim10$--100\,$M_\odot$\,yr$^{-1}$ \citep{Kennicutt98} for a Ly$\alpha$ escape
fraction $f_{\rm esc}\simeq0.1$, derived from their equivalent widths \citep{Sobral_Matthee2019}. These values are typical
of star-forming galaxies at $z\sim5$, and indicate ongoing star formation in the hosts of these LRDs. Since Ly$\alpha$
photons escape through channels of low neutral gas column density, which can also let ionising photons out
\citep{Verhamme2015}, these LRDs may also contribute to the reionisation of the surrounding intergalactic medium. Their
Ly$\alpha$ emission may also be extended \citep[][] {Torralba2026}, as in the Ly$\alpha$ haloes and nebulae observed around quasars at $z\sim3$--6,
which are powered by the ionising radiation escaping from the central sources
\citep{Cantalupo2014,Borisova2016,ArrigoniBattaia2019,Farina2019}.

Ly$\alpha$ may also trace the cold gas accreting onto the haloes, as in the Ly$\alpha$ filaments feeding the group RO-1001
at $z=2.91$ in COSMOS \citep{Daddi2021}. The cooling of the accreted gas is expected to produce
$L_{\rm Ly\alpha}\sim10^{42}$--$10^{43}$\,erg\,s$^{-1}$ in group-mass haloes \citep{Dijkstra09,Goerdt10,FaucherGiguere10}.
Applying the mean halo growth rate of \citet{Fakhouri2010} to the halo masses of the LRD systems, and assuming the cosmic
baryon fraction, we estimate baryonic accretion rates of $\sim10^3$--$10^4\,M_\odot$\,yr$^{-1}$, more than enough to
sustain the inferred star formation. Whether it is powered by star formation or by the cooling of the accreted gas, the Ly$\alpha$ emission therefore points
to an abundant supply of cold gas. All four Ly$\alpha$-emitting LRDs lie in spectroscopic systems or have a spectroscopic
companion, although this is partly a selection effect, since their redshifts come from programmes targeting Ly$\alpha$
emitters.

\begin{figure}[t!]
\centering
\includegraphics[width=\columnwidth]{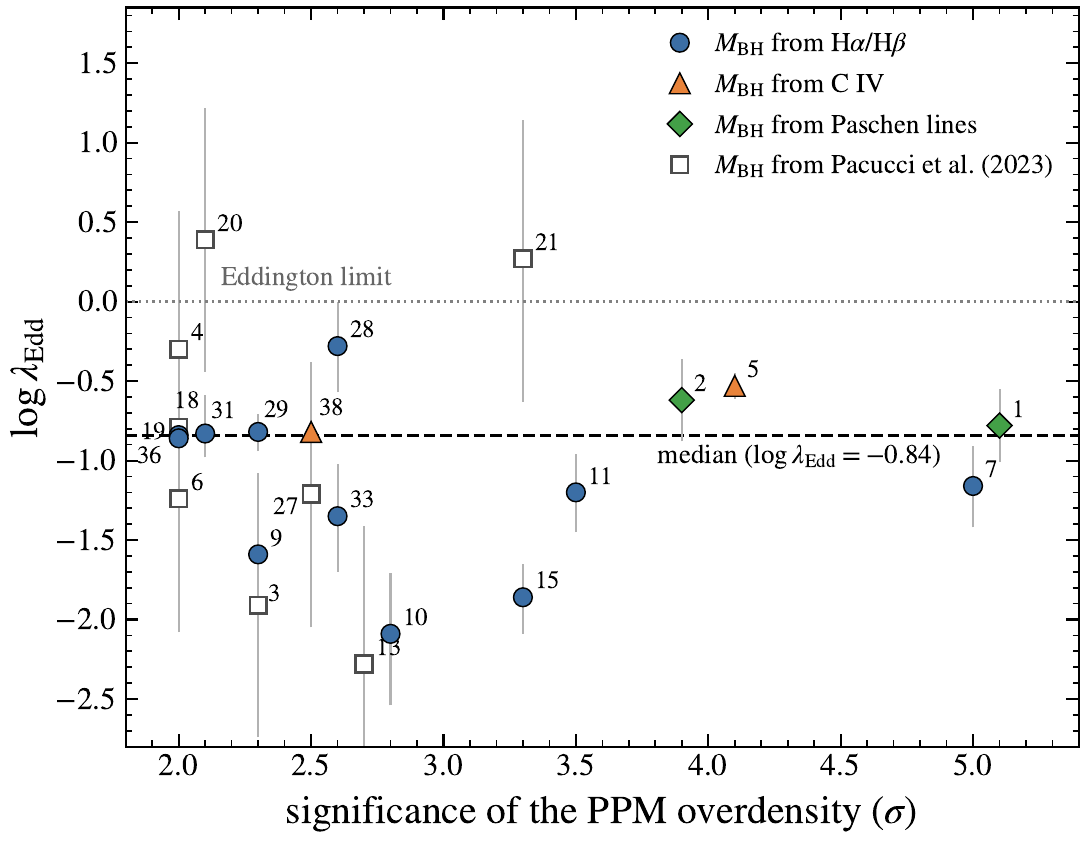}
\caption{Eddington ratio of the LRDs versus the significance of their associated PPM overdensity.}
\label{fig:edd_sig}
\end{figure}

\subsection{Environment and black hole growth}
\label{sec:disc_bh}

In this section we investigate the possible connection between environmental properties and those associated
with the accretion onto the SMBHs. Neither the black hole masses of the LRDs nor the stellar masses of their
host galaxies show a significant dependence on the environment, namely on the PPM overdensity significance or on the halo mass
(Table~\ref{tab:lrd_systems}).

Figure~\ref{fig:edd_sig} displays the Eddington ratio as a function of the significance of the PPM overdensity. The LRDs in our sample accrete efficiently, with a median $\log\lambda_{\rm Edd}\simeq-0.9$. The Eddington ratios of sources associated with PPM overdensities exhibit a slightly higher median Eddington ratio ($\log\lambda_{\rm Edd}=-0.84$) than those of sources for which no overdensity was detected ($\log\lambda_{\rm Edd}=-1.02$), with the median increasing to $-0.78$ when considering only overdensities detected at $>3\sigma$. This corresponds to an enhancement by a factor of $\simeq1.5$--$1.7$ in the median Eddington ratio.  These differences are intriguing, but not statistically significant (e.g. Mann--Whitney nor the Kolmogorov--Smirnov tests).

The absence of a clear trend is expected. The dynamical time of the groups hosting the LRDs is $t_{\rm dyn}\sim R_{200}/\sigma_v
\sim0.3$--0.7\,Gyr, a large fraction of the age of the Universe at $z\sim3$--6, whereas the accretion rate of a black hole
can vary on timescales of $\lesssim1$--10\,Myr. The large-scale environment can set the conditions for growth, namely the
halo mass and the gas supply, but the instantaneous accretion rate is regulated on the scale of the host galaxy and its
nucleus.

Altogether, while we do not observe a clear trend with the overdensity significance, our analysis suggests nevertheless that the dense
environments in which the LRDs reside favour efficient accretion onto their black holes, for instance through a large supply of
cold gas along filaments or through interactions and mergers (Sect.~\ref{sec:disc_accretion}). Several of our LRDs show close
companions or tidal-like features in the JWST images (Appendix~\ref{app:overdensity_plots}), in line with the growing number of dual LRDs
and LRDs with close companions \citep{Merida2025,tanaka2026,Barger2026}, and with the proposal that major mergers trigger the LRD
phase \citep{Urrutia26}.

\subsection{High-redshift large-scale overdense structures at $z\simeq4.6$, $5.1$ and $7$}
\label{sec:high-z}

\begin{figure}
\centering
\includegraphics[width=\columnwidth]{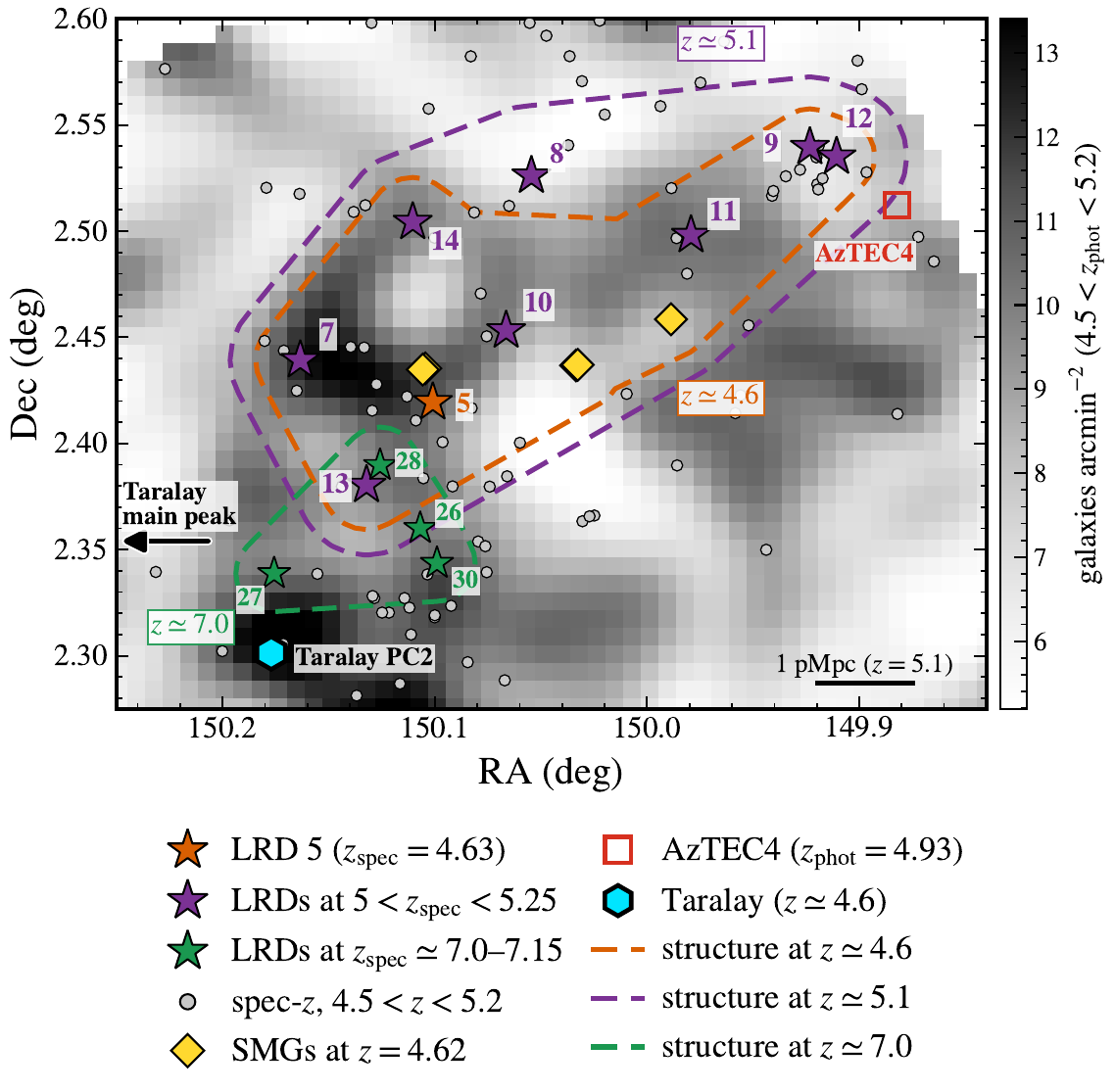}
\caption{Zoom on the central region of the field around nothern LRDs (see Fig.~\ref{fig:sky_coverage}), where three structures overlap in projection. The greyscale shows the surface density of
COSMOS-Web galaxies at $4.5<z_{\rm phot}<5.2$, and grey circles the spectroscopically confirmed galaxies in the same redshift
range. Stars mark the LRDs and colour-coded by structure.}
\label{fig:zoom_structures}
\end{figure}

Further spectro-photometric characterisation of the LRDs' environment  reveals three newly discovered overdense regions that host several LRDs (Fig.~\ref{fig:zoom_structures}):

\vspace{-8pt}
\begin{itemize}
\item \textit{A structure at $z\simeq4.6$.} There is evidence that several LRDs may belong to a common overdense large-scale structure at $z\simeq4.6$, which extends over a projected region containing LRD\,5, 7, 9, 10, 11, 12, 13, and 14. LRD~5 ($z_{\rm spec}=4.633$) belongs to a spectroscopic system at $z_{\rm group}=4.632$,
with four members and $\sigma=377\pm127$\,km\,s$^{-1}$ (Sect.~\ref{sec:spec_systems}). Similarly, the PPM finds an overdensity at $z_{\rm ov }=4.67$. In the same region, additional sources (LRDs~7, 9, 10, 11, 12, and 13) have redshifts $z_{\rm spec}\simeq5$, hence  higher than LRD~5. Nevertheless, the PPM finds overdensities along their line of sights around $z_{\rm ov}\simeq4.6$ (see Tables~\ref{tab:ppm_dz06} and \ref{tab:ppm_dz06_far}), so that they may be associated with a common foreground large-scale structure. It extends over 6.3~pMpc in projection along the NW-SE direction (identified as dashed orange line in Fig.~\ref{fig:zoom_structures}) and possibly includes the  Taralay protocluster \citep{Lemaux2018,Staab2024} at a similar redshift $z\simeq4.6$, for which in Fig.~\ref{fig:zoom_structures} we highlight the PC2 peak to the south-east (i.e. about 3~pMpc from LRD~5 in projection).
Further spectroscopic analysis supports these results, as there are 15 spectroscopic galaxies at $4.5<z_{\rm spec}<4.8$ \citep{Khostovan26} and three SMGs 
at $z\simeq4.62$ identified by \citet{Mitsuhashi21} 
in the field of these LRDs, that is, about $\sim3$ times the value expected from the field.\\
\vspace{-8pt}
\item \textit{A possible structure at $z\simeq5.1$.} 
We find evidence for an additional spectroscopically-identified overdense large scale structure, as 
traced by the aforementioned eight sources (LRDs 7--14) within $5.0<z_{\rm spec}<5.3$. They span an extended region of the sky of about 6~pMpc in projection along the NW-SE direction (Fig.~\ref{fig:zoom_structures}).
Interestingly, two spectroscopic systems are found among them at $z_{\rm group}=5.133$ and 5.192, around
LRDs~11 and 12 and around LRD~13, respectively, each with three members and velocity dispersions of $\simeq300$--600\,km\,s$^{-1}$
(Table~\ref{tab:lrd_systems}). 
The SMG AzTEC4, 0.8\,pMpc from LRD~12, has $z_{\rm phot}=4.93^{+0.43}_{-1.11}$
\citep{Smolcic2017}, also at a similar redshift. \\
\vspace{-8pt}
\item \textit{A group of LRDs at $z\simeq7$.} LRDs~26, 27, and 28 form a spectroscopic system at
$z_{\rm group}=7.019$ (Sect.~\ref{sec:fof}). LRD~30 ($z_{\rm spec}=7.145$) lies nearby on the sky, within $\simeq1.4$\,pMpc, but is
offset by $\simeq5.3$\,pMpc along the line of sight. All these LRDs may thus belong to a common large scale structure (see Fig.~\ref{fig:zoom_structures}). Notably, Ly$\alpha$ protocluster LAGER-z7OD1 at
$z=6.93$ \citep{Hu21} is at $\simeq9.5$\,pMpc to the east and at $\simeq3.8$\,pMpc along the line of sight. 
\end{itemize}
\vspace{-5pt}
\noindent The presence of these large scale structures may still be due to selection biases: the clustering of these LRDs on the sky may indeed reflect the footprint of the survey from which most of them originate
\citep[e.g.][]{Lin26}, and their redshifts within each structure span $\simeq100$\,cMpc along the line of sight. \\

\section{Summary and Conclusions}
\label{sec:conclusions}

We have carried out the first systematic characterisation of the megaparsec-scale environments of spectroscopically confirmed
LRDs. Our sample comprises 38 LRDs at $2.9\lesssim z_{\rm spec} \lesssim 10.4$ in COSMOS-Web. We combined a search for photometric
overdensities with the PPM, applied homogeneously to the whole sample up to $z\simeq10$, with an LRD-centred search for
spectroscopic systems, which provides spectroscopic confirmation and dynamical masses. Our main results are
the following.
\vspace{-8pt}
\begin{itemize}
\item The majority, 23 of the 38 LRDs ($61^{+7}_{-8}\%$) are in photometrically-selected overdensities. 
This fraction is similar, but possibly lower, than that of radio galaxies and SMGs. The redshifts of the overdensities agree with those
of the LRDs within $\sigma[\delta z/(1+z_{\rm spec})]=0.052$.\\
\vspace{-8pt}
\item The overdensities have radii of 0.3--0.9\,pMpc. The LRDs are offset from the
overdensity peaks by 0.1--0.8\,pMpc, and the richest overdensities tend to have the largest offsets. The LRDs are therefore
embedded in overdense regions, but not necessarily centred with the densest regions of protoclusters.\\
\vspace{-8pt}
\item Thirteen spectroscopic systems with at least three members contain 16 LRDs, with velocity dispersions of $\simeq260$--$500\,{\rm km\,s^{-1}}$ and dynamical masses
$\log(M_{200}/M_\odot)\simeq12.6$--13.3 (median 12.9), typical of galaxy groups. \\
\vspace{-8pt}
\item Compared with the known structures in COSMOS, only four LRDs lie in the central region of a structure, while 16 lie in the
outskirts and 18 are not associated with any. The two most robust central associations, at $z\simeq2.9$ (Forge I and II) reside in two groups within 0.1\,pMpc of the spine of a filament that extends over $\simeq13$\,pMpc in projection.\\
\vspace{-8pt}
\item We identify newly discovered overdense large-scale structures hosting several LRDs at $z\simeq4.6$, 5.1 and 7, possibly linked to some known protoclusters (e.g. Taralay at $z\simeq4.6$). \\
\vspace{-8pt}
\item The haloes of the LRD systems are massive enough to develop hot atmospheres, but lie in the regime in which cold streams
along the filaments of the cosmic web can penetrate them and sustain their star formation activity. Four LRDs show narrow Ly$\alpha$ emission
(FWHM\,$\lesssim400\,{\rm km\,s^{-1}}$), that indicates significant star
formation rates of $\sim10$--$100\,M_\odot\,{\rm yr}^{-1}$ in their hosts.\\
\vspace{-8pt}
\item LRDs in our sample accrete efficiently (median $\log\lambda_{\rm Edd}\simeq-0.9$), with enhancement by a factor of $\simeq1.5$--$1.7$ from LRDs in the field to those in overdensities.\\
\vspace{-8pt}
\item Along the lines of sight of the LRDs, we detect eleven high-significance (3.2--7.4$\sigma$) protocluster candidates at $2.5\leq z_{\rm ov}\leq10.9$, several of which are among the most distant protocluster candidates identified so far \citep[see e.g. A2744-z7p9OD and MACS0416-OD-z8p5 at $z\gtrsim8$,][]{Morishita2023,Hashimoto2023,Fudamoto2026}, and are excellent targets for spectroscopic follow-ups.
A blind PPM search over the whole COSMOS-Web field, rather than along the lines of sight of the LRDs,
would provide a homogeneous census of protocluster candidates up to $z\sim10$, against which the environments of LRDs could be
compared with those of matched control samples of galaxies.
\end{itemize}
\vspace{-5pt}
Altogether, our results show that LRDs typically reside in group-scale haloes embedded in filaments and in the outskirts of
protoclusters. This picture helps to reconcile the apparently discrepant results in the literature, which have found LRDs both in
isolated regions and in groups or rich structures. These environments can provide a large supply of cold gas along the
filaments, as well as interactions and mergers, which can sustain both star formation and the rapid growth of their
overmassive black holes. The large-scale environment can thus set the conditions for black hole growth, while the
instantaneous accretion rate is regulated on the scale of the host galaxy.

\bibliographystyle{aa}
\bibliography{biblio}

\begin{appendix}
\section{Black hole mass: special cases}
\label{app:extra_material}
\subsection*{LRD\,5}
We estimated the black hole mass of LRD\,5 from the broad \ion{C}{iv}\,$\lambda1549$ emission line in the DEIMOS spectrum
(L739170, $z=4.634$, \citealt{hasinger_deimos_2018}). We modelled the line with Gaussian components on top of a power-law continuum fitted in line-free windows
(rest-frame 1440--1470\,\AA\ and 1690--1720\,\AA), fitting the nearby \ion{He}{ii}\,$\lambda1640$ and \ion{O}{iii}]\,$\lambda1663$
lines simultaneously. An associated narrow \ion{C}{iv} doublet absorber at $z_{\rm abs}\simeq4.632$, lying on the line peak, was
masked from the fit. We measure ${\rm FWHM}(\ion{C}{iv})=3800\pm300$\,km\,s$^{-1}$, where the uncertainty covers the spread among
different systematics (statistical errors from Monte Carlo resampling are $\approx50$\,km\,s$^{-1}$). Since
the spectrum is not flux-calibrated, we scaled it to the COSMOS2025 NB816 photometry (rest-frame $\approx1450$\,\AA), obtaining
$\log(L_{\ion{C}{iv}}/{\rm erg\,s^{-1}})=44.15\pm0.10$. We then applied the line-luminosity calibration of \citet{Shen2011}, as
adopted by \citet{Shaw2012}, which does not depend on the rest-frame UV continuum:
\begin{equation}
\log\left(\frac{M_{\rm BH}}{M_\odot}\right) = 1.52 + 0.46\,\log\left(\frac{L_{\ion{C}{iv}}}{10^{44}\,{\rm erg\,s^{-1}}}\right)
+ 2\,\log\left(\frac{\rm FWHM}{\rm km\,s^{-1}}\right).
\label{eq:civ}
\end{equation}
This gives $\log(M_{\rm BH}/M_\odot)=8.75\pm0.08$, consistent the continuum-based estimate from the
\citet{Vestergaard2006} calibration, $\log(M_{\rm BH}/M_\odot)=8.54\pm0.07$, taking both statistical and systematic uncertainties into account.  With $\log(L_{\rm bol}/{\rm erg\,s^{-1}})=46.32\pm0.004$,
the Eddington ratio is $\log\lambda_{\rm Edd}=-0.53\pm0.08$ ($\lambda_{\rm Edd}\approx0.3$). The quoted uncertainties are
statistical only: single-epoch virial estimates carry an additional systematic uncertainty of $\approx0.3$--0.4\,dex, which also
applies to the estimate for LRD\,38 below.

\subsection*{LRD\,17} 
The COSMOS2025 catalogue contains two entries at the position of LRD\,17, separated by $0.32''$: ID 423241, with
$\log(M_\star/M_\odot)=6.55$ and $z_{\rm phot}=0.45$, and ID 423240, with its $\log(M_\star/M_\odot)=8.06$ and
$z_{\rm phot}=5.78$, in good agreement with $z_{\rm spec}=5.640$. Their separation is below the resolution of the ground-based
photometry, so the two entries most likely correspond to a single object split into two components by the deblending. We adopt
ID 423240, whose photometric redshift confirms the association and whose stellar mass is consistent with those of the other LRDs at
similar redshift, and correct its mass to the spectroscopic redshift ($-0.02$\,dex).

\subsection*{LRD\,38}
CW-LRD-z10 was selected as a $z>10$ LRD candidate from its NIRCam--MIRI colours by \citet{Tanaka25}, and its
redshift, $z_{\rm spec}=10.361$, was measured with NIRSpec/PRISM by \citet{Tanaka26} from the Ly$\alpha$ break and tentative
\ion{C}{iv} and [\ion{O}{iii}]\,$\lambda4363$ lines. At this redshift the broad Balmer lines fall outside the NIRSpec coverage. We
estimated $L_{5100}$ by power-law interpolation between the $F444W$ and $F770W$ fluxes, which bracket the observed wavelength of
rest-frame 5100\,\AA\ (5.79\,$\mu$m). For the black hole mass, we used the \ion{C}{iv} line flux of \citet{Tanaka26}, corresponding
to $\log(L_{\ion{C}{iv}}/{\rm erg\,s^{-1}})=42.12\pm0.10$, with Eq.~(\ref{eq:civ}). The line is unresolved in the PRISM spectrum
($R\simeq80$ at 1.76\,$\mu$m for a point source; \citealt{deGraaff26}), so we assumed FWHM$\,=1500$--3000\,km\,s$^{-1}$, typical of
the broad lines of LRDs \citep[e.g.][]{Greene2026,matthee2024}, giving $\log(M_{\rm BH}/M_\odot)=7.01$--7.61. We adopt the central
value, with an uncertainty combining in quadrature half of this range, the zero-point uncertainty of the calibration (0.22\,dex)
and the line-flux uncertainty (Table~\ref{tab:bh_properties}); since the line width is assumed, this estimate is only indicative.
No reliable SED-based stellar mass is available, as the galaxy-only fits of \citet{Tanaka25} either fail to reproduce the
photometry or require an unphysically large stellar mass; we therefore derived it from the black hole mass by inverting the
\citet{Pacucci23} relation (Sect.~\ref{sec:mstar}).
\begin{figure}
  \centering
  \includegraphics[width=0.5\textwidth]{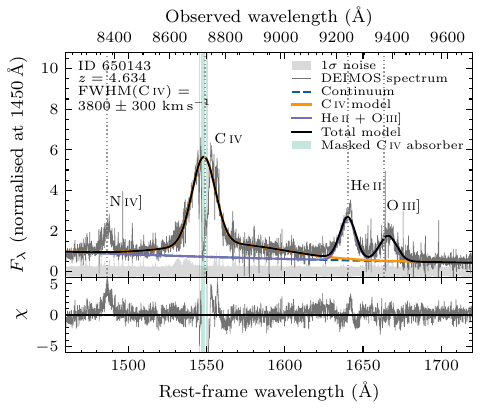}
  \caption{Spectral fit of the \ion{C}{iv}\,$\lambda1549$ region in the DEIMOS spectrum of COSMOS2025 ID~650143 ($z = 4.634$). The spectrum (grey) is normalised to the continuum at rest-frame 1450\,\AA; the shaded grey band shows the $1\sigma$ noise. The model consists of a power-law continuum (dashed blue), the \ion{C}{iv} emission (orange), and \ion{He}{ii}\,$\lambda1640$ and \ion{O}{iii}]\,$\lambda1663$ (purple); the total model is shown in black. The associated narrow \ion{C}{iv} doublet absorber at $z_{\rm abs} \simeq 4.632$ (green bands) was masked from the fit. The lower panel shows the residuals in units of the noise. \ion{N}[{iv}]\,$\lambda1486$ is visible but not included in the model.}
  \label{fig:civ_fit}
\end{figure}

\section{LRD-centred group finder}
\label{app:FoF_LRDs}

Searching for spectroscopic companions within a projected radius and a velocity interval around a target object is a
well-established approach in studies of the environments of high-redshift radio galaxies \citep{Venemans07}, quasars
\citep{Kashino23,Wang24,Champagne25}, and LRDs \citep{Schindler25,Schindler2026}.

{For each LRD at spectroscopic redshift $z_{\rm spec}$, we searched for galaxies within a cylindrical volume
defined by a maximum projected physical separation and a maximum rest-frame line-of-sight velocity offset. Each candidate galaxy
$i$, at redshift $z_i$ and angular separation $\theta_i$ from the LRD, is assigned a velocity offset $\delta v_i$ and a projected
physical separation $R_{{\rm proj},i}$, defined as
\begin{equation}
\delta v_i = c\,\frac{z_i - z_{\rm spec}}{1 + z_{\rm spec}}, \qquad
R_{{\rm proj},i} = D_{\rm A}(z_{\rm spec})\,\theta_i ,
\label{eq:dv_rproj}
\end{equation}
where $D_{\rm A}$ is the angular diameter distance. A galaxy is considered a potential companion if it satisfies both conditions
\begin{equation}
R_{{\rm proj},i} < R_{\rm link} = 2\,{\rm pMpc}
\quad {\rm and} \quad
|\delta v_i| < \delta v_{\rm link} = 750\,{\rm km\,s^{-1}} .
\label{eq:link}
\end{equation}
The projected linking length, $R_{\rm link}=2$\,pMpc, corresponds to approximately 12--16\,cMpc at $z\simeq5$--7, consistent with
the expected extent of the progenitors of present-day groups and clusters at these redshifts \citep{Chiang13}. It is also the
smallest projected radius for which systems with at least three spectroscopic members can be identified in our sample. The
velocity threshold, $\delta v_{\rm link}=750$\,km\,s$^{-1}$, corresponds to approximately $\pm1.7\sigma_v$ for a
$10^{13}\,M_\odot$ halo at $z\simeq5$ \citep{Carlberg97}. At $z\simeq5$--7, this interval corresponds to a distance of 
approximately 1\,pMpc along the line-of-sight, comparable to the projected search scale. The relatively narrow velocity window
reduces the contamination from unrelated galaxies along the line of sight, while retaining potential members of the same
structure.}

{The linking is performed only with respect to the position and redshift of the LRD, to prevent artificial
percolation along filaments or through chance alignments in the sparse spectroscopic sample. Other LRDs satisfying the same
criteria are included as members, and systems identified around different LRDs that share members are merged to avoid double
counting. We define $N_{\rm tot}$ as the total number of galaxies in each system, including the LRD, and retain the associations
with $N_{\rm tot}\geq3$ as candidate spectroscopic systems.}

{For each candidate system, we estimated its mean redshift, $z_{\rm group}$, and the rest-frame line-of-sight
velocities of its members relative to it:
\begin{equation}
v_i=c\,\frac{z_i-z_{\rm group}}{1+z_{\rm group}} .
\label{eq:vi}
\end{equation}
We estimated the velocity dispersion, $\sigma_v$, with the gapper estimator \citep{Beers90}, which is particularly suitable for
systems with few spectroscopic members:
\begin{equation}
\sigma_v=\frac{\sqrt{\pi}}{N_{\rm tot}(N_{\rm tot}-1)}\sum_{i=1}^{N_{\rm tot}-1}i\,(N_{\rm tot}-i)\,(v_{i+1}-v_i)\;.
\label{eq:gapper}
\end{equation}
The uncertainties on $\sigma_v$ were estimated with 2000
bootstrap resamplings of the member velocities.}

{To obtain an indicative dynamical mass scale for the systems, we used the relations of \citet{Carlberg97}:
\begin{equation}
M_{200}=\frac{3\,\sigma_v^3}{10\,G\,H(z_{\rm group})},
\qquad
R_{200}=\frac{\sqrt{3}\,\sigma_v}{10\,H(z_{\rm group})},
\label{eq:m200}
\end{equation}
where $G$ is the gravitational constant and $H(z_{\rm group})$ is the Hubble parameter at the mean redshift of the system. The
uncertainties on the velocity dispersions were propagated to the masses. A similar method was adopted, for example, by
\citet{Laishram2026} for a group at $z\simeq5$.}

{These masses must be interpreted with caution. At these redshifts, the systems may still be forming and are not
necessarily virialised. Moreover, with only three or four members, the velocity dispersion, and therefore the mass, is very
uncertain. The narrow velocity window may lead to underestimated masses, while non-virialised motions may have the opposite
effect. We therefore consider $M_{200}$ only as an indication of the halo mass scale, and not as a precise measurement.}

Figure~\ref{fig:cone} shows the distribution of the spectroscopic galaxies and of the LRDs in redshift and position. The zoom on
$4.25<z_{\rm spec}<6.25$ (bottom panel) shows that the LRDs at $5.0<z_{\rm spec}<5.25$ (LRDs~7--14) are concentrated in a narrow
range of declination, and that several of them are associated with both a spectroscopic system and a PPM overdensity.

\begin{figure}
\centering
\includegraphics[width=\linewidth]{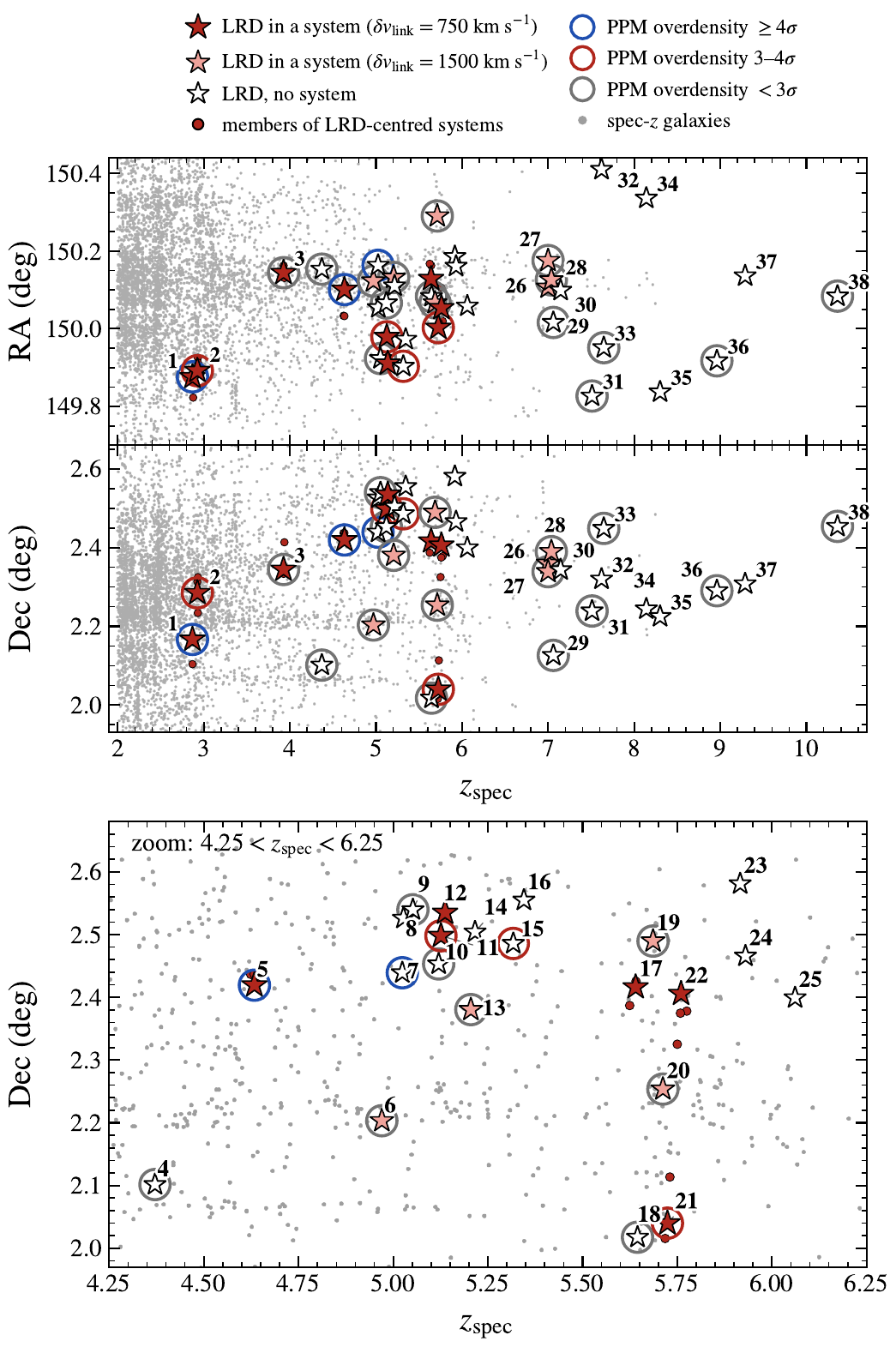}
\caption{Redshift--position (cone) diagrams of the spectroscopic galaxies and LRDs in the field. Top and middle panels: right ascension
and declination, respectively, as a function of spectroscopic redshift. Bottom panel: zoom on $4.25<z_{\rm spec}<6.25$ in declination,
where most of the LRDs are found.}
\label{fig:cone}
\end{figure}

\section{Double sources and LRD companions}
\label{app:morphology}

\begin{figure*}[h!]
   \centering
   \includegraphics[width=0.65\linewidth]{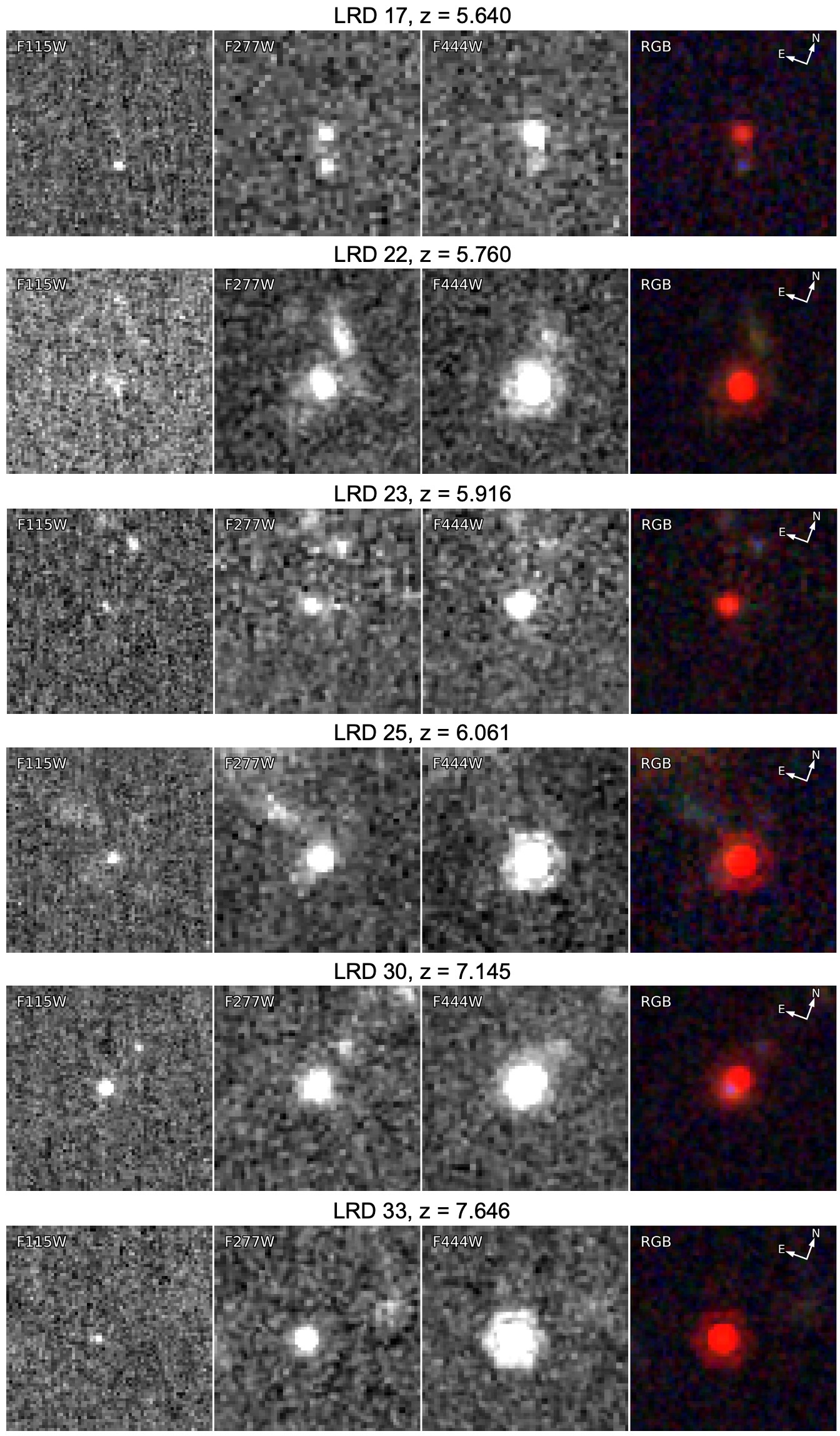}
      \caption{Stamps from 2$^{\prime\prime}$ cutouts in the 30-mas resolution JWST/NIRCam $F115W$, $F227W$, $F444W$ filters and the colour composite RGB for LRDs in our sample showing double configurations, companions or interesting morphology. }
         \label{fig:lrd_rgb}
\end{figure*}
We visually inspected RGB images of all LRDs in our sample, built from the JWST/NIRCam $F115W$, $F277W$, $F444W$ imaging of COSMOS-Web. The large majority appear as isolated, compact red point sources, as expected for LRDs. However, a subset show additional structure in their immediate surroundings, which we briefly describe here (Fig.~\ref{fig:lrd_rgb}).

Two sources appear double. LRD~17 is resolved into two distinct components separated by $0.3\arcsec$ ($\simeq1.9$\,pkpc at the LRD redshift): the compact red LRD, which dominates in $F444W$, and a bluer companion detected in $F115W$ and only faint at longer wavelengths. LRD~30 also shows a second component, a compact blue source on top of the LRD itself, slightly offset by $\lesssim0.15\arcsec$ ($\lesssim0.8$\,pkpc) to the south. It may be a distinct companion or an off-centre UV-bright knot. A possible third, fainter source lies $\simeq0.5\arcsec$ ($\simeq2.5$\,pkpc) to the north.
LRD~25 and LRD~22 show signs of a possible interaction with a companion, with asymmetric bridge-like extensions or tidal-like features. Finally, two further LRDs show faint neighbours rather than resolved double components. LRD~23 has a compact, bluer source $\simeq0.65\arcsec$ ($\simeq3.8$\,pkpc) to the north. LRD~33 has a diffuse, faint source $\simeq0.9\arcsec$ ($\simeq4.4$\,pkpc) to the north-west, seen mainly in $F277W$. 

None of these neighbours has a spectroscopic redshift, so chance projections cannot be ruled out. If physically associated, they would add to the growing number of LRDs found in close pairs or with nearby companions. Dual LRDs at projected separations of $\sim$1--7\,kpc have indeed been found in COSMOS-Web \citep{tanaka2026}, behind Abell~370 \citep{Merida2025} and in A2744, where most LRDs appear as compact pairs \citep{Barger2026}. Blue or UV-bright companions within a few kpc are common \citep{rinaldi2025, chen2025, Baggen2026}, and two have been spectroscopically confirmed at the LRD redshift \citep{Pacucci2026}. These findings have been read as evidence that interactions or mergers may trigger or end the LRD phase \citep{tanaka2026, Merida2025, Merida2026}, a scenario that spectroscopy of the companions of the LRDs studied in this work could test.

\begin{table*}[b]
\renewcommand{\thetable}{D.1}
\centering
\footnotesize
\setlength{\tabcolsep}{3pt}
\renewcommand{\arraystretch}{1.1}
\caption{PPM overdensities in the field of the LRDs, with $0.10\leq|\delta z|/(1+z_{\rm spec})<0.19$.}
\label{tab:ppm_dz06_far}
\begin{tabular}{lccccccccccc}
\hline\hline
Name & $z_{\rm spec}$ & (R.A.)$_{\rm ov}$ & (Dec.)$_{\rm ov}$ & $\theta_{\rm ov}$ & $z_{\rm ov}$ & $\delta z/(1+z_{\rm spec})$ & Sig. & $N_{\rm selected}$ & $\mathcal{R}_{\rm PPM}$ & $\mathcal{R}_{\rm ov}$ & $f_{\rm mask}$ \\
  &  & (J2000) & (J2000) & ($''$) &  &  & ($\sigma$) & ($N_{\rm mfd}$) & ($''$) & ($''$) &  \\
(1) & (2) & (3) & (4) & (5) & (6) & (7) & (8) & (9) & (10) & (11) & (12) \\
\hline
LRD\,12 & 5.137 & 09:59:35.4 & +02:33:49.4 & 113.1 & $4.40\pm0.06$ & $-0.121$ & 2.5 & 51 (36.2) & 134 & 115 & 0.05 \\
LRD\,14 & 5.216 & 10:00:29.6 & +02:29:47.3 & 54.8 & $4.42\pm0.08$ & $-0.127$ & 3.8 & 60 (36.5) & 85 & 56 & 0.05 \\
LRD\,17 & 5.640 & 10:00:26.4 & +02:23:03.1 & 133.9 & $4.68\pm0.08$ & $-0.145$ & 4.1 & 133 (88.9) & 134 & 88 & 0.10 \\
LRD\,17 & 5.640 & 10:00:34.7 & +02:24:47.4 & 58.0 & $6.43\pm0.07$ & $+0.119$ & 2.0 & 8 (3.8) & 104 & 72 & 0.12 \\
LRD\,22 & 5.760 & 10:00:06.6 & +02:24:56.2 & 100.6 & $6.83\pm0.09$ & $+0.158$ & 2.1 & 6 (2.0) & 104 & 96 & 0.24 \\
LRD\,23 & 5.916 & 10:00:36.9 & +02:34:51.6 & 115.8 & $6.63\pm0.06$ & $+0.104$ & 2.1 & 7 (1.7) & 134 & 123 & 0.37 \\
LRD\,24 & 5.930 & 10:00:41.7 & +02:26:59.0 & 74.2 & $6.63\pm0.09$ & $+0.102$ & 2.3 & 16 (8.1) & 104 & 68 & 0.02 \\
LRD\,26 & 6.999 & 10:00:29.3 & +02:20:18.9 & 95.0 & $6.11\pm0.07$ & $-0.111$ & 2.2 & 7 (2.7) & 104 & 95 & 0.05 \\
LRD\,30 & 7.145 & 10:00:25.5 & +02:20:10.4 & 37.6 & $8.31\pm0.08$ & $+0.142$ & 2.3 & 5 (1.4) & 85 & 35 & 0.10 \\
LRD\,34 & 8.140 & 10:01:20.0 & +02:14:16.1 & 25.4 & $6.41\pm0.07$ & $-0.190$ & 2.2 & 6 (2.1) & 60 & 38 & 0.02 \\
LRD\,34 & 8.140 & 10:01:17.9 & +02:13:13.0 & 95.9 & $9.29\pm0.06$ & $+0.126$ & 2.5 & 3 (0.5) & 104 & 96 & 0.11 \\
LRD\,35 & 8.300 & 09:59:22.6 & +02:14:06.7 & 44.3 & $7.33\pm0.07$ & $-0.104$ & 3.1 & 17 (6.7) & 85 & 61 & 0.03 \\
\hline
\end{tabular}
\tablefoot{Column description as in Table~\ref{tab:ppm_dz06}. Overdensities taken from the PPM run with $\Delta z=0.295$.}
\vspace*{4cm}
\end{table*}
\addtocounter{table}{-1}

\section{Overdensity plots}
\label{app:overdensity_plots}

\begin{figure*}[h]
   \centering
   \includegraphics[width=\linewidth]{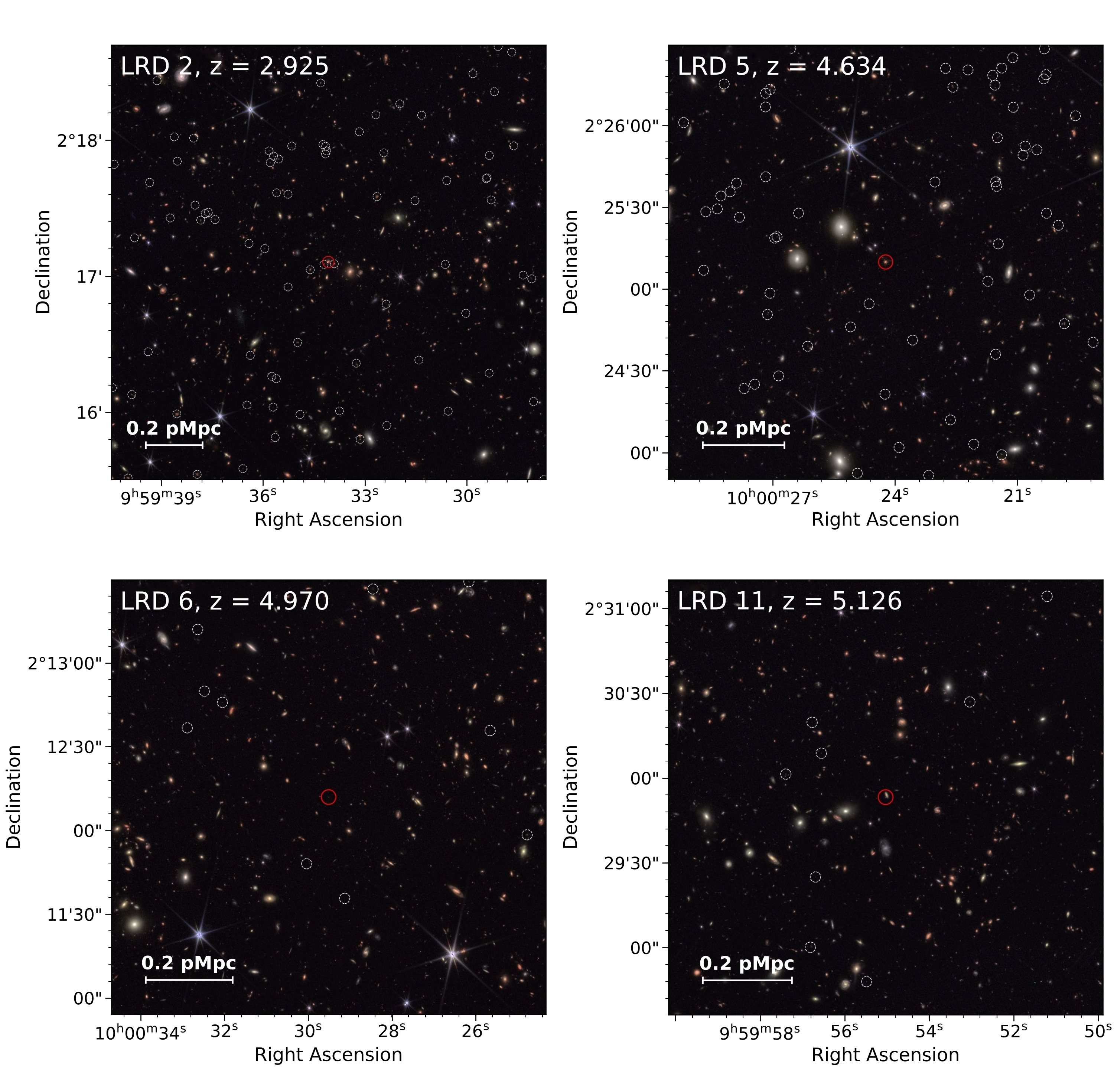}
    \caption{JWST/NIRCam RGB composites (R = $F444W$, G = $F277W$, B = $F115W$)
    of the fields around four of the spectroscopically confirmed LRDs in our sample. The red circle marks the LRD; white dashed
    circles mark galaxies with photometric redshifts consistent
    with the LRD spectroscopic redshift (as described in the text). The scale bar shows 0.2\,pMpc at the
    redshift of each LRD.}
    \label{fig:lrd_env}
\end{figure*}

Figure~\ref{fig:lrd_env} shows the JWST RGB composite images of the field around four LRDs from our selected LRD sample. White dashed circles mark COSMOS2025 galaxies whose photometric redshift is consistent with the LRD spectroscopic redshift, namely $z_{\rm spec}$ lies within the 68\% confidence interval (i.e. $2\,\sigma_z$) of the galaxy’s photometric redshift probability distribution (approximated to a Gaussian). We further require $\sigma_z/(1+z) \leq$ 0.1 to exclude galaxies with poorly constrained photometric redshifts.
Figure~\ref{fig:ppm_dm_a} shows, for the 23 LRDs associated with a PPM overdensity with $|\delta z|/(1+z_{\rm spec})<0.1$ (Table~\ref{tab:ppm_dz06}), the PPM detections and the density map of the associated overdensity. Table~\ref{tab:ppm_dz06_far} summarizes the properties of PPM overdensities in the field of LRDs, as in Table~\ref{tab:ppm_dz06}, but for $0.10\leq|\delta z|/(1+z_{\rm spec})<0.19$.

\begin{figure*}
\centering
\includegraphics[width=0.85\textwidth]{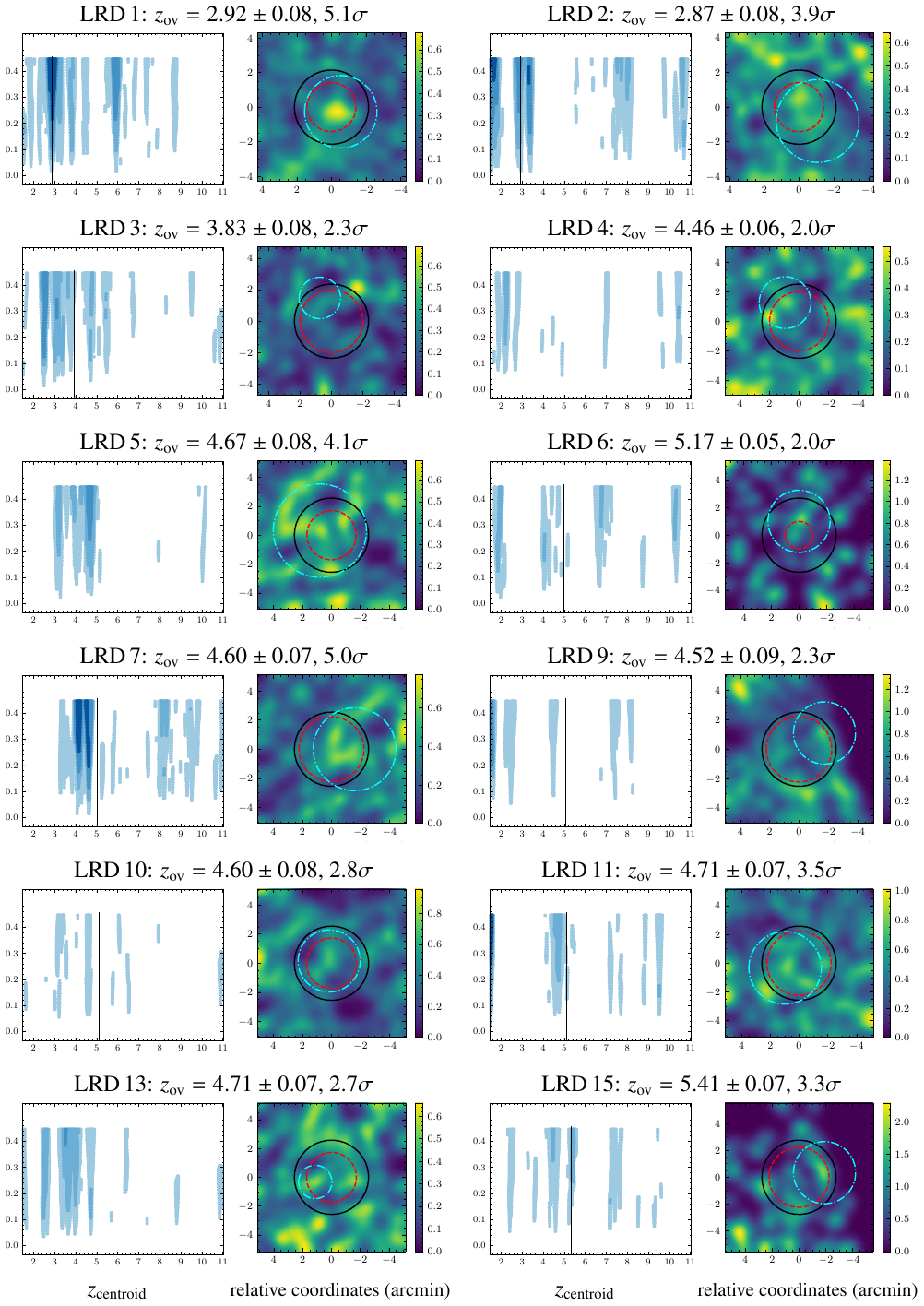}
\caption{PPM results for the 23 LRDs associated with an overdensity (Table~\ref{tab:ppm_dz06}). For each LRD, the left panel shows
the PPM detections as a function of the slice centroid $z_{\rm centroid}$ ($x$-axis) and width $\Delta z$ ($y$-axis), with darker colours for higher
significance (from $2\sigma$, in steps of $1\sigma$) and the vertical line at the $z_{\rm spec}$ of the LRD. The right panel shows
the normalised density map, in projected coordinates (arcmin) relative to those of the LRD, with circles of radius 1\,pMpc at
$z_{\rm ov}$ (solid black) and $\mathcal{R}_{\rm PPM}$ (dashed red), and the wavelet peak with radius $\mathcal{R}_{\rm ov}$
(dot-dashed cyan).}
\label{fig:ppm_dm_a}
\end{figure*}

\begin{figure*}
\centering
\includegraphics[width=0.85\textwidth]{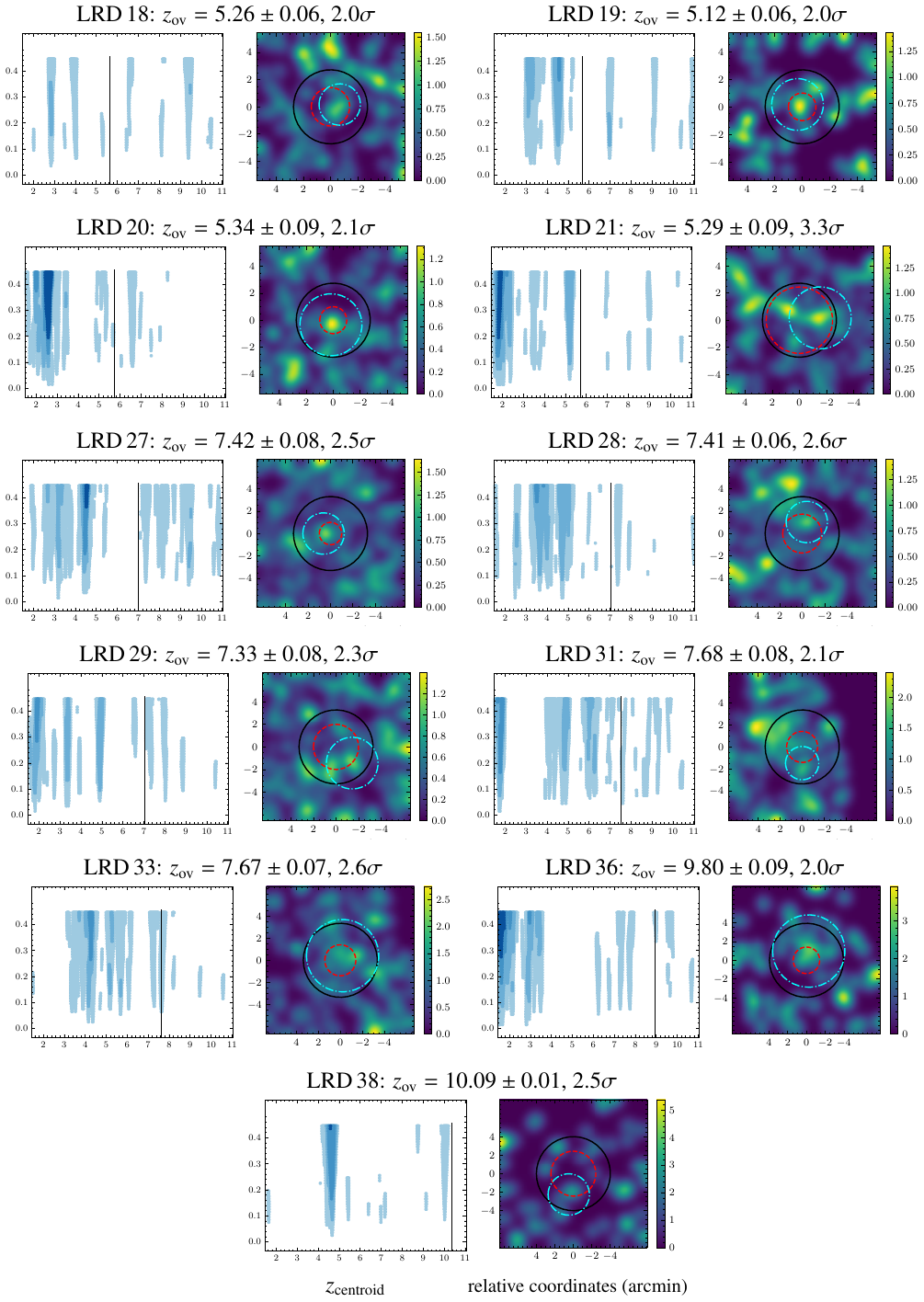}
\addtocounter{figure}{-1}
\caption{Continued from the previous page.}
\end{figure*}

\end{appendix}
\end{document}